\documentclass[aps,prd,reprint,superscriptaddress,amsmath,amssymb,longbibliography]{revtex4-2}
\usepackage{bm}
\usepackage{graphicx}
\usepackage{capt-of}
\usepackage{booktabs}
\usepackage{xcolor}
\usepackage{array}
\usepackage{microtype}
\usepackage[colorlinks=true,linkcolor=blue,citecolor=blue,urlcolor=blue]{hyperref}
\hypersetup{pdftitle={Extreme-mass-ratio inspirals in rotating black-hole spacetimes with dark matter and modified gravity}}

\begin{document}
\raggedbottom
\title{Distinguishability of dark matter and modified gravity effect in extreme-mass-ratio inspirals through orbital dephasing evolution}
\author{Yao-Lin Huang}
\affiliation{School of Physics, Wuhan University, Wuhan 430072, China}

\author{Xi-Long Fan}
\email[]{xilong.fan@whu.edu.cn}
\affiliation{School of Physics, Wuhan University, Wuhan 430072, China}

\author{Kun Meng}
\email[]{kunmeng@wfu.edu.cn}
\affiliation{School of Physics and Electronic Information, Weifang University, Weifang 261061, China}

\author{Zong-Hong Zhu}
\email[]{zhuzh@whu.edu.cn}
\affiliation{School of Physics, Wuhan University, Wuhan 430072, China}

\begin{abstract}
	 In this work, we investigate the distinguishability of dark matter and modified gravity effect in  extreme-mass-ratio inspirals (EMRIs) within a unified framework of Kerr-like spacetimes. Specifically, we consider the cored Navarro--Frenk--White (cored-NFW) and Einasto dark matter models, as well as scalar--tensor--vector (STV) and four-dimensional Einstein--Gauss--Bonnet (4D-EGB) gravity. We derive analytical expressions for the third-order far-field quadrupole fluxes to drive the adiabatic evolution of inclined spherical orbits and construct the corresponding numerical kludge waveforms in the quadrupole--octupole approximation. We find three distinct patterns of orbital evolution and dephasing relative to Kerr among the four models throughout the parameter ranges considered. The cored-NFW model exhibits positive dephasing, whereas STV and 4D-EGB exhibit negative dephasing. The Einasto model also exhibits negative dephasing, the vast majority of which accumulates during the second half of the inspiral. In our mismatch analysis of twelve-month inspirals, the smallest parameters for which the waveform mismatch relative to Kerr exceeds our adopted threshold are $\lambda_E=0.30$ for Einasto, $\eta=10^{-6}$ for cored-NFW with $\lambda_c=1$, $\alpha_{\mathrm{STV}}=10^{-5}$ for STV, and $\hat{\alpha}=10^{-6}$ for 4D-EGB. Direct waveform comparisons further show that, for the parameters considered here, every waveform distinguishable from Kerr is also distinguishable from those of the other three models. We also show that systematic deviations in waveform modeling can be comparable to or exceed those induced by dark matter and modified gravity. These results provide a new perspective on distinguishing the imprints of dark matter and modified gravity on EMRIs waveforms.
\end{abstract}
\maketitle

\section{INTRODUCTION}
\label{sec:intro}
An extreme-mass-ratio inspirals (EMRIs) occur when a stellar-mass compact object of mass $m$ is captured by a supermassive black hole (SMBH) of mass $M$ typically with mass ratio $10^4\sim10^7$ and gradually spirals inward. ~\cite{groupWaveformModellingLaser2025}. From the time gravitational radiation begins to dominate the orbital evolution until the secondary crosses the innermost stable orbit and plunges into the SMBH, the large mass ratio allows the secondary to complete about \(10^{-4}\sim 10^{-5}\) cycles of orbits, during which the binary continuously emits millihertz gravitational waves (GWs) that can be observed by future space-based GW detectors such as the Laser Interferometer Space Antenna (LISA) and TianQin ~\cite{bakerLaserInterferometerSpace2019,fanScienceTianQinObservatory2020}. Owing to their complex orbital dynamics and the large orbital phase accumulated during the inspiral, EMRIs are highly sensitive to the geometric and physical properties of spacetime near the event horizon of the SMBH, and this sensitivity is ultimately reflected in the GW waveform, making EMRIs powerful probes of the physics in this strong-field region ~\cite{colpiLISADefinitionStudy2024}.

The astrophysical environments around SMBHs are thought to be complex and may include accretion disks and infalling matter; in particular, accretion disks are thought to facilitate the formation of EMRIs ~\cite{panFormationRateExtreme2021,levinStarburstsNearSupermassive2007}. In addition, dark matter (DM) may cluster at the centers of galaxies and around black holes to form density halos or spikes. For example, boson clouds can form around rotating black holes through superradiance, where the ultralight bosons constituting these clouds, such as axions and dark photons, are considered potential DM candidates~\cite{cardosoGravitationalWavesExtrememassratio2022,dysonscalarcloud2025,duqueEMRIultralight2024}. In the cold dark matter (CDM) model, the density distribution of halos is commonly described by the Navarro--Frenk--White (NFW) profile~\cite{navarroNFWProfile1997}, whereas observations of some dwarf and low-surface-brightness galaxies favor finite-density cores over central cusps~\cite{changcoredNFW2021}. Furthermore, both the DM-induced deformation of the spacetime geometry around the central black hole~\cite{xuBlackHoleSpacetime2018,xuDeformedBlackHole2021,cardosoBlackHolesGalaxies2022} and the gravitational drag, known as dynamical friction, exerted by DM on the secondary compact object can alter the inspiral and leave observable imprints on the resulting EMRIs waveform~\cite{mengGravitationalWavesExtreme2025,daiExtremeMassRatio2024,maityDarkMatterAffecting2026,mitraDMSpikeEMRI2025}.

On the other hand, the spacetime geometry in the strong-field region near the event horizon may deviate from that predicted by general relativity (GR). Even a small deviation from GR can give rise to an appreciable phase difference in the GW waveform over the long inspiral~\cite{qiaoGravitationalWavesExtreme2024,xiaProbingKalbRamondField2025,wuProbingParitybreakingBlackhole2026}. Furthermore, in scalar--Einstein--Gauss--Bonnet (sEGB) gravity, for example, the coupling of a scalar field to the Gauss--Bonnet term~\cite{juliePostNewtonianDynamicsBlack2019} can cause the secondary black hole in an EMRIs to acquire a scalar charge and emit scalar radiation, which has been shown to significantly affect the inspiral and may allow future LISA observations to place stringent constraints on the scalar charge and hence on the coupling constant~\cite{maselliDetectingFundamentalFields2022}.

Although numerous studies have investigated the effects of either the DM environment around SMBHs or deviations from GR on EMRIs, the observed waveform ultimately reflects the combined effects of various physical processes~\cite{copparoniEnvironmentalEffectsVs2026,barausseCanEnvironmentalEffects2014}. Just as DM and modified gravity often provide competing explanations for the same observational phenomena, such as galactic rotation curves~\cite{galaxycurve2020}, they may also offer alternative explanations for the same deviation from the standard Kerr waveform. To disentangle their effects on EMRIs waveforms, we must first determine whether these effects exhibit distinct behaviors. Of course, as discussed above, one characteristic feature of the DM environment is dynamical friction, whereas in sEGB gravity the secondary black hole may carry a scalar charge and emit scalar radiation. In addition, the use of different methods and approximations can introduce systematic differences in EMRIs calculations that may exceed those arising from the different physical models. It is therefore necessary to compare the effects of DM and modified gravity within a unified framework whenever possible. Ref~\cite{ziPreliminaryForecastingConstraint2026} investigated the combined effects of DM dynamical friction, accretion-disk friction, and scalar radiation on EMRIs. Subsequently, Ref~\cite{ziProbingBeyondvacuumGeneral2026} developed a unified perturbative framework to evaluate the contributions of DM perturbations, dynamical friction, and scalar radiation in sEGB gravity to the energy balance of EMRIs on a Schwarzschild background. A natural next step is to investigate, within a more unified framework, whether EMRIs on more general orbits can distinguish the effects of DM and modified gravity on the Kerr-like geometry.

In this work, we provide a unified description of two DM models, the cored Navarro--Frenk--White (cored-NFW) and Einasto models~\cite{fathiAdaptiveRayTracing2026}, as well as scalar--tensor--vector (STV) gravity~\cite{moffatBlackHolesModified2015} and four-dimensional Einstein--Gauss--Bonnet (4D-EGB) gravity~\cite{kumarRotatingBlackHoles2020}, within a class of axisymmetric, nonvacuum metrics of Petrov type D~\cite{guoTeukolskylikeEquationsNonvacuum2024}. Unlike the cored-NFW model, in which the surrounding DM halo deforms the black hole spacetime~\cite{senjayaCoredNavarroFrenkWhiteDark2026}, the Einasto model represents a special case in which the DM distribution itself constitutes the source of the static, spherically symmetric regular black hole~\cite{konoplyaDarkMatterHalo2026}. Of the two modified theories of gravity, STV gravity provides an alternative to DM in explaining galactic rotation curves~\cite{moffatMOGWeakField2013}, whereas 4D-EGB gravity is a widely studied higher-curvature extension of GR~\cite{glavanEinsteinGaussBonnetGravity2020,fernandes4DEinsteinGaussBonnetReview2022}. We note that Tahura et al.~\cite{tahuraProbingBeyondKerrSpacetimes2026} independently employed the same class of Kerr-like metrics to investigate the effects of modified gravity on quasicircular equatorial EMRIs. For simplicity, we neglect dynamical friction due to DM, which allows us to treat both DM and modified gravity models on an equal footing as geometric deviations from the standard Kerr spacetime and thus investigate whether their effects can be distinguished through EMRIs without any a priori assumption about their distinguishability. Within this fully unified framework, we consider inclined spherical orbits, derive unified expressions for the quadrupole flux\cite{petersGravitationalRadiationPoint1963,petersGravitationalRadiationMotion1964} in the third-order far-field approximation, and calculate the corresponding adiabatic evolution\cite{hughesEvolutionCircularNonequatorial2000,hughesAdiabaticWaveformsExtreme2021}. We then use the numerical kludge (NK) method\cite{babakKludgeGravitationalWaveforms2007} to compute waveforms in the quadrupole--octupole approximation and assess their distinguishability through waveform mismatches. In addition, we investigate the separate contributions of the background metric and the GW fluxes to deviations from Kerr EMRIs and compare them with the systematic deviations introduced by the approximations and numerical algorithms employed.

The remainder of this paper is organized as follows. In Sec.~\ref{sec:models}, we present the four models in a unified metric form. Section~\ref{sec:geodesics} describes the adiabatic orbital evolution and NK waveform construction. Section~\ref{sec:result} presents our results and analysis of the inspirals and waveforms. In Sec.~\ref{sec:errors}, we vary the background geometry and the GW fluxes separately to assess their effects on the waveforms. Finally, we conclude in Sec.~\ref{sec:conclusions}. Unless otherwise stated, we use geometrized units with $G=c=1$.

\section{UNIFIED DEFORMED KERR METRIC}
\label{sec:models}
\begin{table*}[t]
	\caption{Model-dependent radial functions $\mu_i(R)$ in the unified Kerr-like metric and the corresponding Kerr limits. Here, $\lambda_E=h/M$ and $\lambda_c=r_c/M$ are the dimensionless scale radii, $\eta=4\pi\hat{\rho}_0\lambda_c^2$ with $\hat{\rho}_0=M^2\rho_0$, and $\alpha_{\mathrm{STV}}$, $\hat{\alpha}=\alpha_E/M^2$ are the dimensionless deformation parameters of STV and 4D-EGB gravity, respectively.}
	\label{tab:models}
	\renewcommand{\arraystretch}{1.9}
	\begin{tabular}{lll}
		\toprule
		Model & $\mu_i(R)$ & Kerr limit\\
		\midrule
		Kerr & $1$ & ---\\
		Einasto & $\displaystyle 1-\left(1+\frac R{\lambda_E}+\frac{R^2}{2\lambda_E^2}\right)e^{-R/\lambda_E}$ & $\lambda_E\to0$\\
		cored-NFW & $\displaystyle 1+\frac R2-\frac R2\exp\!\left\{\eta\lambda_c\left[\frac1{R+\lambda_c}-\frac2R\ln\!\left(1+\frac R{\lambda_c}\right)\right]\right\}$ & $\eta\to0$\\
		STV & $\displaystyle 1-\frac{\alpha_{\mathrm{STV}}}{2R(1+\alpha_{\mathrm{STV}})}$ & $\alpha_{\mathrm{STV}}\to0$\\
		4D-EGB & $\displaystyle \frac{R^3}{64\pi\hat{\alpha}}\left[\sqrt{1+\frac{128\pi\hat{\alpha}}{R^3}}-1\right]$ & $\hat{\alpha}\to0$\\
		\bottomrule
	\end{tabular}
\end{table*}
\subsection{Dark-Matter Models}
Of the two DM profiles considered here, the Einasto profile has been found to provide a better fit than the NFW profile to DM halos in high-resolution $N$-body simulations\cite{navarroDiversitySimilaritySimulated2010}, whereas the cored-NFW profile is motivated by observations favoring finite-density cores over central cusps in some dwarf and low-surface-brightness galaxies\cite{changcoredNFW2021,senjayaCoredNavarroFrenkWhiteDark2026}. The corresponding Kerr-like spacetimes are constructed from static, spherically symmetric seed metrics through a modified Newman--Janis procedure\cite{azregAinouGeneratingRotatingRegular2014}. The seed metrics take the form\cite{fathiAdaptiveRayTracing2026}
\begin{align}
	\mathrm{d}s^2
	=-f_i(r)\,\mathrm{d}t^2
	+\frac{\mathrm{d}r^2}{f_i(r)}
	+r^2\,\mathrm{d}\Omega^2,
	\label{eq:seed-metric}
\end{align}
where $i=\mathrm{E},\mathrm{cNFW}$ present Einasto and cored-NFW respectively. We introduce the mass function $m_i(r)$ through
\begin{align}
	f_i(r)=1-\frac{2m_i(r)}{r}.
	\label{eq:seed-mass-function}
\end{align}
where $m_i(r)$ is the Misner--Sharp mass~\cite{misnerRelativisticEquationsAdiabatic1964} for the static, spherically symmetric seed spacetime. This function facilitates a unified description of the two DM models.

The Einasto model considered here describes a regular black-hole geometry sourced by an anisotropic matter distribution with an Einasto density profile. The density is nonnegative, monotonically
decreasing, and finite everywhere, with a finite total mass\cite{konoplyaDarkMatterHalo2026}. It's given by
\begin{align}
	\rho(r)=\rho_0
	\exp\!\left[-\left(\frac{r}{h}\right)^{1/n}\right],
	\qquad n>0,
	\label{eq:einasto-density}
\end{align}
where $h$ is the characteristic scale and $\rho_0$ is the central density. For the density profile given in Eq.~\eqref{eq:einasto-density}, the mass enclosed within a radius $r$ and the total mass $M$ of the Einasto DM distribution are given by
\begin{align}
	m_{\mathrm{E}}(r)&=4\pi\int_0^r x^2\rho(x)\,\mathrm{d}x,
	\label{eq:einasto-enclosed-mass}\\
	M&=\lim_{r\to\infty}m_{\mathrm{E}}(r)
	=4\pi h^3 n\Gamma(3n)\rho_0.
	\label{eq:einasto-total-mass}
\end{align}
Thus, specifying the DM density profile determines the metric through the Einstein field equations. Analytical expressions for the corresponding spherically symmetric regular black hole metric are available for $n=1$ and $n=1/2$. For simplicity, we choose the $n=1$ profile, for which the metric function is
\begin{align}
	\begin{aligned}
		f_{\mathrm{E}}(r)
		={}&1-\frac{2M}{r}+\left(
		\frac{2M}{r}
		+\frac{2M}{h}
		+\frac{Mr}{h^2}
		\right)e^{-r/h}.
	\end{aligned}
	\label{eq:einasto-seed}
\end{align}
As $r\to\infty$, the geometry approaches the Schwarzschild spacetime, allowing the total DM mass $M$ to be identified with the ADM mass of the spacetime. In this picture, the black hole itself is sourced by a highly concentrated DM distribution. For sufficiently small but nonzero $h/M$, the configuration admits an event horizon enclosing most of the DM mass and thus describes a regular black hole. This is the case considered in this work.

In contrast to the Einasto model, the cored-NFW model describes a central Schwarzschild black hole embedded in a DM halo~\cite{senjayaCoredNavarroFrenkWhiteDark2026}. The corresponding density profile belongs to the double-power-law family
\begin{align}
	\rho(r)=\rho_0
	\left(\frac{r}{r_c}\right)^{-\gamma}
	\left[
	1+\left(\frac{r}{r_c}\right)^\alpha
	\right]^{(\gamma-\beta)/\alpha}.
	\label{eq:double-power-density}
\end{align}
In Eq.~\eqref{eq:double-power-density}, the standard NFW profile corresponds to $(\alpha,\beta,\gamma)=(1,3,1)$ and provides a successful description of dark matter halos in CDM simulations. However,observations of dwarf and low-surface-brightness galaxies favor central density cores in many systems. Setting $\gamma=0$ while retaining
$\alpha=1$ and $\beta=3$ replaces the central cusp with a finite-density core and ensures the relativistic asymptotic behavior far from the halo core\cite{changcoredNFW2021}. We refer to this $(1,3,0)$ profile as the cored-NFW model.

In this construction, the halo modifies the geometry of a central Schwarzschild black hole. The corresponding static, spherically symmetric geometry differs from the Einasto case: it describes a Schwarzschild black hole deformed by a prescribed dark matter halo profile. The deformed metric function is given by
\begin{align}
		f_{\mathrm{cNFW}}(r)
		=\exp\!\left\{
		\eta r_c\left[
		\frac{1}{r+r_c}
		-\frac{2}{r}
		\ln\!\left(1+\frac{r}{r_c}\right)
		\right]
		\right\}-\frac{2M}{r}
	\label{eq:cnfw-seed}
\end{align}
where $\eta=4\pi\rho_0r_c^2$, and $\rho_0$ and $r_c$ are the central halo density and characteristic scale, respectively. The profile can also be written as
\begin{align}
	\rho(r)=\frac{\eta r_c}{4\pi(r+r_c)^3}.
	\label{eq:cnfw-density}
\end{align}
Unlike in the Einasto case, $M$ here denotes the mass of the central black hole alone, excluding the mass of the surrounding DM halo. In this work, the influence of the DM halo is taken into account solely through the deformation of the background spacetime.

Finally, applying the modified Newman--Janis procedure to both seed metrics yields the corresponding Kerr-like geometries~\cite{fathiAdaptiveRayTracing2026}. Their departures from the Kerr geometry are entirely encoded in the radial function
\begin{align}
	\Delta_i(r)	=r^2-\mathcal{F}_i(r)+a^2 =r^2-2r\mu_i(r)+a^2
	\label{eq:dm-radial-function}
\end{align}
where \(\mu_i(r)=\mathcal{F}_i(r)/(2r)\). As shown in the following subsection, the Kerr-like geometries associated with the two modified-gravity models considered here can also be written in the same form.

\subsection{Modified-Gravity Models}
Similarly, the Kerr-like geometries of the STV and 4D-EGB models considered here can be obtained from their respective static, spherically symmetric seed metrics through the Newman--Janis procedure.

STV gravity was proposed by Moffat~\cite{moffatScalarTensorVectorGravity2006}, with the action
\begin{align}
	S=S_{\mathrm{Grav}}+S_{\phi}+S_S+S_M
	\label{eq:stv-action}
\end{align}
where $S_{\mathrm{Grav}}$, $S_{\phi}$, $S_S$, and $S_M$ denote the gravitational, vector-field, scalar-field, and matter contributions, respectively. Under a set of simplifying assumptions, the field equations take the form \cite{moffatBlackHolesModified2015}:
\begin{align}
	R_{\mu\nu}
	&=-8\pi G T_{\phi\mu\nu},
	\label{eq:stv-einstein-equation}
\\
	\nabla_{\nu}B^{\mu\nu}
	&=\frac{1}{\sqrt{-g}}
	\partial_{\nu}\left(\sqrt{-g}B^{\mu\nu}\right)=0,
	\label{eq:stv-vector-equation}
\\
	0&=\nabla_{\sigma}B_{\mu\nu}
	+\nabla_{\mu}B_{\nu\sigma}
	+\nabla_{\nu}B_{\sigma\mu},
	\label{eq:stv-bianchi-identity}
\\
	T_{\phi\mu\nu}
	&=-\frac{1}{4\pi}
	\left(
	B_{\mu}{}^{\sigma}B_{\nu\sigma}
	-\frac14 g_{\mu\nu}B^{\sigma\beta}B_{\sigma\beta}
	\right)
	\label{eq:stv-stress-tensor}
\end{align}
Here, $B_{\mu\nu}=\partial_\mu\phi_\nu-\partial_\nu\phi_\mu$ and $G=G_N(1+\alpha_{\mathrm{STV}})$, where $G_N$ is Newton's
gravitational constant. The corresponding static, spherically symmetric seed metric function is
\begin{align}
	f_{\mathrm{STV}}(r)=1-\frac{2G M_0}{r}
	+\frac{\alpha_{\mathrm{STV}}G_N G M_0^2}{r^2},
	\label{eq:stv-seed}
\end{align}
where $\alpha_{\mathrm{STV}}>0$ is a dimensionless parameter characterizing the deviation from GR. Following the conventions
of Ref.~\cite{qiaoGravitationalWavesExtreme2024}, we set $G_N=1$ and express the ADM mass as $M=(1+\alpha_{\mathrm{STV}})M_0$.

For 4D-EGB gravity, the $D$-dimensional EGB action is~\cite{fernandes4DEinsteinGaussBonnetReview2022}
\begin{align}
	S_{\mathrm{EGB}}
	&=\frac{1}{16\pi G_D}
	\int \mathrm{d}^D x\,\sqrt{-g}
	\left(R_{\mathrm{Ric}}
	+\alpha\mathcal{L}_{\mathrm{GB}}\right),
	\label{eq:egb-action}
	\\
	\mathcal{L}_{\mathrm{GB}}
	&=R^{\mu\nu\rho\sigma}R_{\mu\nu\rho\sigma}
	-4R^{\mu\nu}R_{\mu\nu}+R_{\mathrm{Ric}}^2.
	\label{eq:gb-lagrangian}
\end{align}
Here, $R_{\mathrm{Ric}}$ is the Ricci scalar, $G_D$ is the $D$-dimensional gravitational constant, and $\alpha$ is the Gauss--Bonnet coupling constant, with dimensions of mass squared in geometric units. The modified Einstein equations in vacuum are
\begin{align}
	G_{\mu\nu}=R_{\mu\nu}-\frac12 R_{\mathrm{Ric}}g_{\mu\nu}
	=-\alpha H_{\mu\nu},
	\label{eq:egb-field-equation}
\end{align}
where
\begin{align}
	H_{\mu\nu}
	={}&2\Bigl(
	R_{\mathrm{Ric}}R_{\mu\nu}
	-2R_{\mu\sigma}R^{\sigma}{}_{\nu}
	-2R_{\mu\rho\nu\sigma}R^{\rho\sigma}
	\notag\\
	&+R_{\mu}{}^{\sigma\rho\beta}R_{\nu\sigma\rho\beta}
	\Bigr)-\frac12\mathcal{L}_{\mathrm{GB}}g_{\mu\nu}.
	\label{eq:egb-lanczos-tensor}
\end{align}
Rescaling $\alpha\rightarrow16\pi\alpha_E/(D-4)$ and taking the $D\rightarrow4$ limit of the static, spherically symmetric field equations yields the following metric function for $\alpha_E>0$~\cite{glavanEinsteinGaussBonnetGravity2020}
\begin{align}
	f(r)=1+\frac{r^2}{32\pi\alpha_{E}}
	\left(1\pm\sqrt{1+\frac{128\pi\alpha_{E} M}{r^3}}\right).
	\label{eq:egb-seed}
\end{align}
We choose the negative branch of Eq.~\eqref{eq:egb-seed}, which asymptotically approaches the Schwarzschild spacetime with ADM mass $M$.

As in the DM case, the radial functions of the Kerr-like metrics in STV and 4D-EGB gravity~\cite{kumarRotatingBlackHoles2020} can be written in the same form as Eq.~\eqref{eq:dm-radial-function},
\begin{align}
	\Delta_i(r)=r^2-\mathcal{F}_i(r)+a^2=r^2-2r\mu_i(r)+a^2.
	\label{eq:mog-radial-function}
\end{align}
Thus, the Kerr-like metrics of both DM and modified-gravity models can be expressed in a unified form.

\subsection{Unified Description of the Metrics}
A class of stationary, axisymmetric, nonvacuum spacetimes of Petrov type D can be described by the metric~\cite{guoTeukolskylikeEquationsNonvacuum2024}
\begin{align}
	\mathrm{d}s^{2}
	&=A(r,\theta)\Bigg[-\frac{L(r)}{\Sigma}\left(\mathrm{d}t-a\sin^{2}\theta\,\mathrm{d}\phi\right)^{2}+\frac{\Sigma}{L(r)}\,\mathrm{d}r^{2}
	\notag\\
	&+\Sigma\,\mathrm{d}\theta^{2}+\frac{(r^{2}+a^{2})^{2}\sin^{2}\theta}{\Sigma}\left(\mathrm{d}\phi	-\frac{a}{r^{2}+a^{2}}\,\mathrm{d}t
	\right)^{2}	\Bigg]
	\label{eq:type-d-metric}
\end{align}
Here, $\Sigma=r^2+a^2\cos^2\theta$, $A(r,\theta)$ is the conformal factor, and $L(r)$ is the radial deformation function. The Kerr metric is recovered for $A(r,\theta)=1$ and $L(r)=r^2-2Mr+a^2$. For the four Kerr-like geometries considered here, these functions take the form
\begin{align}
	A(r,\theta)=1,\qquad
	L(r)=\Delta_i(r)=r^{2}-\mathcal{F}_{i}(r)+a^{2}.
	\label{eq:metric-deformation}
\end{align}
Here, $i$ labels the model, $M$ denotes the central black hole mass parameter, and $a>0$ is the spin parameter. Thus, within the framework considered here, the effects of both DM and modified gravity on the central black hole spacetime can be interpreted in a unified manner as deviations from Kerr induced by effective stress-energy tensors. In this work, we focus on the observable imprints of these model-dependent geometric deviations on EMRIs.

A similar description of deviations from Kerr through a single radial function was independently adopted by Tahura et al.~\cite{tahuraProbingBeyondKerrSpacetimes2026} EMRIs study. Their parametrized Kerr metric coincides with Eq.~\eqref{eq:type-d-metric} for $A(r,\theta)=1$ and $A_5(r)=L(r)$, while they expand $A_5(r)$ in powers of $M/r$, we retain the explicit radial dependence of each model in the background metric.

For convenience, we introduce the dimensionless Boyer--Lindquist (BL) coordinates $R=r/M$ and $T=t/M$, and the dimensionless spin parameter $\chi=a/M$. The model parameters are likewise rescaled as
\begin{align}
	\hat{\rho}(R)=M^2\rho(r),\;\lambda_E=\frac{h}{M},\; \lambda_c=\frac{r_c}{M},\;\hat{\alpha}=\frac{\alpha_E}{M^2}.
	\label{eq:model-rescaling}
\end{align}
For simplicity, we use the same symbols for the dimensionless functions $\mu_i(R)=\mu_i(r)/M$ and $\mathcal{F}_i(R)=\mathcal{F}_i(r)/M^2$. The dimensionless line element $\mathrm{d}\sigma^2=\mathrm{d}s^2/M^2$ then takes the unified form
\begin{align}
	\mathrm{d}\sigma^{2}
	&=g_{\mu\nu}\mathrm{d}x^{\mu}\mathrm{d}x^{\nu}=-\left(1-\frac{\mathcal{F}_{i}(R)}{\Sigma}\right)\mathrm{d}T^{2}\notag\\
	&-\frac{2\chi\mathcal{F}_{i}(R)\sin^{2}\theta}{\Sigma}
	\,\mathrm{d}T\,\mathrm{d}\phi+\frac{\Sigma}{\Delta_i}\,\mathrm{d}R^{2}
	+\Sigma\,\mathrm{d}\theta^{2}\notag\\
	&+\left(R^{2}+\chi^{2}+\frac{\chi^{2}\mathcal{F}_{i}(R)\sin^{2}\theta}{\Sigma}\right)\sin^{2}\theta\,\mathrm{d}\phi^{2}
	\label{eq:unified-metric}
\end{align}
where
\begin{align}
	\Delta_i(R)
	&=R^{2}-\mathcal{F}_{i}(R)+\chi^{2},\notag\\
	\mathcal{F}_{i}(R)
	&=2R\mu_i(R),\qquad
	\Sigma=R^{2}+\chi^{2}\cos^{2}\theta.
	\label{eq:unified-metric-functions}
\end{align}
The model-dependent functions $\mu_i(R)$ and their corresponding Kerr limits are summarized in Table~\ref{tab:models}.

\section{Orbital Evolution}
\label{sec:geodesics}
\subsection{Timelike Geodesics}
Starting from the unified metric in Eq.~\eqref{eq:unified-metric}, we derive the timelike geodesic equations for a massive point particle using the Hamilton--Jacobi formalism. The specific Lagrangian is
\begin{align}
	\mathfrak{L}(x^{\mu},\dot{x}^{\mu})=\frac{1}{2}g_{\mu\nu}\dot{x}^{\mu}\dot{x}^{\nu}
	\label{eq:oe-lagrangian}
\end{align}
where an overdot denotes differentiation with respect to the dimensionless proper time $\tau$. The canonical momentum is \(p_{\mu}=\frac{\partial\mathfrak{L}}{\partial\dot{x}^{\mu}}=g_{\mu\nu}\dot{x}^{\nu}\).Stationarity and axisymmetry imply the existence of two Killing vectors, $\partial_T$ and $\partial_\phi$, associated with the conserved specific energy $\mathcal{E}=-p_T$ and specific azimuthal angular momentum $\mathcal{L}_z=p_\phi$, respectively. The corresponding Hamiltonian and Hamilton--Jacobi equation are
\begin{align}
	&H(x^{\mu},p_{\nu})=\frac{1}{2}g^{\mu\nu}p_{\mu}p_{\nu}=-\frac{1}{2}
	\label{eq:oe-hamiltonian}\\
	&H\left(x^{\mu},\frac{\partial S}{\partial x^{\mu}}\right)+\frac{\partial S}{\partial\tau}=0
	\label{eq:oe-hamilton-jacobi}
\end{align}
In general, a solution $S$ of the Hamilton--Jacobi equation that depends on four independent constants of motion constitutes a complete integral~\cite{ferrariGeneralRelativityPhysical2020}, the canonical momenta are then obtained from
\begin{align}
	\frac{\partial S}{\partial x^{\mu}}=p_{\mu}
	\label{eq:oe-action-momentum}
\end{align}
Taking into account the conserved quantities $\mathcal{E}$ and $\mathcal{L}_z$, we adopt the separable ansatz
\begin{align}
	S=\frac{1}{2}\tau-\mathcal{E}T+\mathcal{L}_z\phi+S^{R}(R)+S^{\theta}(\theta).
	\label{eq:oe-action-ansatz}
\end{align}
Substituting Eq.~\eqref{eq:oe-action-ansatz} into Eq.~\eqref{eq:oe-hamilton-jacobi} and separating the radial and polar variables, we obtain the geodesic equations using Eq.~\eqref{eq:oe-action-momentum} together with $p_T=-\mathcal{E}$ and $p_\phi=\mathcal{L}_z$. In terms of Mino time $\lambda$, defined by $\mathrm{d}\tau=\Sigma\,\mathrm{d}\lambda$~\cite{minoPerturbativeApproachOrbital2003}, these equations take the form
\begin{align}
	\left(\frac{\mathrm{d}R}{\mathrm{d}\lambda}\right)^2&=\mathcal{R}(R)
	\label{eq:oe-radial-geodesic}\\
	\left(\frac{\mathrm{d}\cos\theta}{\mathrm{d}\lambda}\right)^2&=\Theta(\theta)
	\label{eq:oe-polar-geodesic}\\
	\frac{\mathrm{d}T}{\mathrm{d}\lambda}&=T_R+T_{\theta}+\chi\mathcal{L}_z
	\label{eq:oe-time-geodesic}\\
	\frac{\mathrm{d}\phi}{\mathrm{d}\lambda}&=\Phi_R+\Phi_{\theta}-\chi\mathcal{E}
	\label{eq:oe-azimuthal-geodesic}
\end{align}
where
\begin{align}
	&\mathcal{R}(R)\equiv\big[(R^2+\chi^2)\mathcal{E}-\chi\mathcal{L}_z\big]^2
	\notag\\
	&\qquad\qquad\qquad\qquad\qquad-\Delta_i\big[ R^2+(\mathcal{L}_z-\chi\mathcal{E})^2+Q\big]
	\label{eq:oe-radial-potential}\\[4pt]
	&\Theta(\theta)\equiv Q-\left[Q+\mathcal{L}_z^2+(1-\mathcal{E}^2)\chi^2\right]\cos^2\theta
	\notag\\
	&\qquad\qquad\qquad\qquad\qquad+(1-\mathcal{E}^2)\chi^2\cos^4\theta
	\label{eq:oe-polar-potential}\\[6pt]
	&T_R\equiv\frac{(R^2+\chi^2)^2}{\Delta_i}\mathcal{E}
	-\frac{R^2+\chi^2}{\Delta_i}\chi\mathcal{L}_z,\quad
	T_{\theta}\equiv-\chi^2\mathcal{E}\sin^2\theta
	\label{eq:oe-time-functions}\\[6pt]
	&\Phi_R\equiv\frac{(R^2+\chi^2)\chi\mathcal{E}-\chi^2\mathcal{L}_z}{\Delta_i},\quad
	\Phi_{\theta}\equiv\frac{\mathcal{L}_z}{1-\cos^2\theta}
	\label{eq:oe-azimuthal-functions}
\end{align}
Here, $Q$ is the third independent constant of motion, known as the Carter constant~\cite{carterGlobalStructureKerr1968}.  In the nonrotating limit, $Q$ reduces to the square of the angular momentum component parallel to the equatorial plane. The dimensionless constants of motion are defined as
\begin{align}
	\mathcal{E}=\frac{\hat{E}}{m},\quad
	\mathcal{L}_z=\frac{\hat{L}_z}{mM},\quad
	Q=\frac{\hat{Q}}{m^2M^2},
	\label{eq:oe-dimensionless-constants}
\end{align}
where $m$ is the mass of the secondary body, and $\hat{E}$, $\hat{L}_z$, and $\hat{Q}$ are the corresponding dimensional constants of motion. The equations retain the same form as those in Kerr spacetime, with all model dependence entering through the radial function $\mu_i(R)$ in $\Delta_i(R)$, as defined in Eq.~\eqref{eq:unified-metric-functions}.

Numerical integration of the geodesic equations requires special treatment of the radial and polar turning points, at which the corresponding velocities change sign. In this work, we restrict our attention to inclined spherical orbits with constant radius $R_0$ and eccentricity $e=0$ for simplicity, focusing on the differences in EMRIs dynamics arising from the different spacetime geometries. We therefore need to consider only the polar turning points. To this end, we introduce a phase variable $\xi$ through~\cite{fujitaAnalyticalSolutionsBound2009}
\begin{align}
	\cos\theta=\cos\theta_{\mathrm{min}}\cos\xi
	\label{eq:oe-polar-phase}
\end{align}
where $\theta_{\mathrm{min}}$ is the minimum polar angle. As $\xi$ increases monotonically from $0$ to $2\pi$, the secondary body completes one polar cycle. The equation governing the polar motion then becomes
\begin{align}
	\frac{\mathrm{d}\xi}{\mathrm{d}\lambda}
	=\sqrt{z_p^2-\beta\cos^2\theta_{\mathrm{min}}\cos^2\xi}>0
	\label{eq:oe-mino-phase}
\end{align}
where
\begin{align}
	z_p=\sqrt{\chi^2(1-\mathcal{E}^2)+\frac{\mathcal{L}_z^2}{\sin^2\theta_{\mathrm{min}}}},\quad
	\beta=\chi^2(1-\mathcal{E}^2)
	\label{eq:oe-polar-coefficients}
\end{align}
Since the metric deformation depends only on the radial coordinate, it does not explicitly enter the polar equation. Combining Eqs.~\eqref{eq:oe-time-geodesic}, \eqref{eq:oe-azimuthal-geodesic}, and \eqref{eq:oe-mino-phase}, we obtain the equations of motion in BL coordinate time,
\begin{align}
	&\frac{\mathrm{d}\xi}{\mathrm{d}T}
	=\frac{\sqrt{z_p^2-\beta\cos^2\theta_{\mathrm{min}}\cos^2\xi}}{D(\xi)}
	\equiv\frac{f(\xi)}{D(\xi)}\notag\\
	&\frac{\mathrm{d}\phi}{\mathrm{d}T}
	=\frac{N_\phi(\xi)}{D(\xi)},\qquad
	N_\phi(\xi)\equiv\Phi_R(R_0)+\Phi_{\theta}(\xi)-\chi\mathcal{E}
	\notag\\
	&D(\xi)\equiv T_R(R_0)+T_{\theta}(\xi)+\chi\mathcal{L}_z
	\label{eq:oe-time-denominator}
\end{align}
We numerically integrate Eq.~\eqref{eq:oe-time-denominator} to obtain $\xi(T)$ and $\phi(T)$, and then calculate $\theta(T)$ using Eq.~\eqref{eq:oe-polar-phase}. The elapsed BL coordinate time and the accumulated azimuthal angle over one polar period are given by
\begin{align}
	\Delta T_\theta=\int_0^{2\pi}\frac{D(\xi)}{f(\xi)}\,\mathrm{d}\xi,
	\qquad
	\Delta\phi_\theta=\int_0^{2\pi}\frac{N_\phi(\xi)}{f(\xi)}\,\mathrm{d}\xi.
	\label{eq:oe-polar-cycle}
\end{align}
The fundamental polar and azimuthal frequencies in BL coordinate time are then given by~\cite{drascoRotatingBlackHole2004}
\begin{align}
	\Omega_\theta=\frac{2\pi}{\Delta T_\theta},\quad\Omega_\phi=\frac{\Delta\phi_\theta}{\Delta T_\theta}.
	\label{eq:oe-BL-frequency}
\end{align}
We next express the constants of motion $(\mathcal{E},\mathcal{L}_z,Q)$ in terms of the observationally accessible orbital parameters $(p,x)$, where $p=R_{0}$ is the dimensionless semilatus rectum and $x=\cos\iota$ characterizes the orbital inclination. The inclination angle $\iota$ is defined by~\cite{hughesAdiabaticWaveformsExtreme2021}
\begin{align}
	\iota=\frac{\pi}{2}-\operatorname{sgn}(\mathcal{L}_z)\theta_{\mathrm{min}} \label{eq:oe-inclination-angle} \\
	\cos\theta_{\mathrm{min}}=z_{\mathrm{m}}=\sqrt{1-x^2}
	\label{eq:oe-inclination}
\end{align}
The polar turning-point condition $\Theta(\theta_{\mathrm{min}})=0$ in Eq.~\eqref{eq:oe-polar-potential} first yields the Carter constant,
\begin{align}
	Q=z_{\mathrm{m}}^2\left[\chi^2(1-\mathcal{E}^2)+\frac{\mathcal{L}_z^2}{1-z_{\mathrm{m}}^2}\right]
	\label{eq:oe-carter-orbital}
\end{align}
Then, following the procedure of Schmidt~\cite{schmidtCelestialMechanicsKerr2002} and imposing the constant-radius conditions,
\begin{align}
	\mathcal{R}(R_0)=0,\quad
	\left.\frac{\mathrm{d}\mathcal{R}}{\mathrm{d}R}\right|_{R_0}=0,
	\label{eq:oe-spherical-conditions}
\end{align}
we obtain the following expressions for $\mathcal{E}$ and $\mathcal{L}_z$,
\begin{align}
	&\mathcal{E}^2=
	\frac{(\rho\kappa+2\sigma\epsilon)
		-\operatorname{sgn}(\mathcal{L}_z)\cdot2\sqrt{\sigma(\sigma\epsilon^2+\rho\kappa\epsilon-\eta\kappa^2)}}{\rho^2+4\sigma\eta}
	\label{eq:oe-spherical-energy}\\
	&\mathcal{L}_z=
	\frac{-\mathcal{E}g_0+\operatorname{sgn}(\mathcal{L}_z)\sqrt{\mathcal{E}^2(g_0^2+f_0h_0)-d_0h_0}}{h_0}
	\label{eq:oe-spherical-angular-momentum}
\end{align}
The coefficients appearing in Eqs.~\eqref{eq:oe-spherical-energy} and \eqref{eq:oe-spherical-angular-momentum} are given explicitly in Appendix~\ref{app:spherical-orbit-coefficients}.

\subsection{NK Waveform}

The NK approach~\cite{babakKludgeGravitationalWaveforms2007} constructs gravitational waveforms by first computing a geodesic in Kerr spacetime and then mapping the trajectory into flat spacetime using Cartesian coordinates. The waveform is subsequently calculated using the weak-field radiation formula developed by Press~\cite{pressGravitationalRadiationSources1977}. Compared with directly solving the Teukolsky equation~\cite{teukolskyPerturbationsRotatingBlack1973}, this approach substantially reduces the computational cost while retaining the main features of the waveform.

Expanding Press's radiation formula in the slow-motion limit and retaining the mass quadrupole, current quadrupole, and mass octupole contributions yields
\begin{align}
	\bar{h}_{ij}(t,\mathbf{x})\simeq\frac{2}{D}
	\left[\ddot{I}^{ij}-2N_k\ddot{S}^{ijk}+N_k\dddot{M}^{ijk}\right]_{t'=t-D},
	\label{eq:oe-multipolar-waveform}
\end{align}
where $\bar{h}_{ij}$ is the trace-reversed metric perturbation, $D$ is the distance to the observer, and $N^i=x^i/D$ is the unit vector pointing toward the observer. Overdots denote derivatives with respect to the source coordinate time $t'$. The mass quadrupole, current quadrupole, and mass octupole moments in Eq.~\eqref{eq:oe-multipolar-waveform} are given, in the point-particle approximation, by
\begin{align}
	&I^{ij}(t')=\int x'^ix'^jT^{00}(t',\mathbf{x}')\,\mathrm{d}^3x'=q^{ij}(t')\simeq mz^iz^j,
	\notag\\
	&S^{ijk}(t')=\int x'^ix'^jT^{0k}(t',\mathbf{x}')\,\mathrm{d}^3x'\simeq v^kI^{ij},\notag\\
	&M^{ijk}(t')=\int x'^ix'^jx'^kT^{00}(t',\mathbf{x}')\,\mathrm{d}^3x'\simeq z^kI^{ij}
	\label{eq:oe-multipole}
\end{align}
Here, $T^{\mu\nu}$ is the source stress-energy tensor, and the Cartesian position of the secondary body is obtained from the mapping
\begin{align}
	z^i=M[X,Y,Z]=MR[\sin\theta\cos\phi,\sin\theta\sin\phi,\cos\theta]
	\label{eq:oe-cartesian-mapping}
\end{align}
where $(X,Y,Z)$ are the dimensionless Cartesian coordinates and $v^i=\mathrm{d}z^i/\mathrm{d}t'$.

The waveform is conventionally expressed in the transverse-traceless (TT) gauge
\begin{align}
	h^{\mathrm{TT}}_{jk}(t,\mathbf{x})=\mathcal{P}_{jkmn}\bar{h}_{mn}(t,\mathbf{x})
	\label{eq:oe-tt-projection}
\end{align}
Here, $\mathcal{P}_{jkmn}=P_{jm}P_{kn}-\frac{1}{2}P_{jk}P_{mn}$ is the TT projection operator, constructed from the transverse projector
\begin{align}
	P^{ij}=\delta^{ij}-N^iN^j=\Theta^i\Theta^j+\Phi^i\Phi^j
	\label{eq:oe-transverse-projector}
\end{align}
The orthonormal spherical basis $(\mathbf{N},\boldsymbol{\Theta},\boldsymbol{\Phi})$ at the observer is given by
\begin{align}
	N^i&=(\sin\Theta\cos\Phi,\,\sin\Theta\sin\Phi,\,\cos\Theta),
	\label{eq:oe-observer-radial}\\
	\Theta^i&=(\cos\Theta\cos\Phi,\,\cos\Theta\sin\Phi,\,-\sin\Theta),
	\label{eq:oe-observer-polar}\\
	\Phi^i&=(-\sin\Phi,\,\cos\Phi,\,0)
	\label{eq:oe-observer-azimuthal}
\end{align}
where $\Theta$ and $\Phi$ denote the polar and azimuthal angles of the GW propagation direction toward the observer, respectively, with the polar axis aligned with the black hole spin. In this basis, the TT waveform can be expressed in terms of the plus and cross polarizations, $h_+$ and $h_\times$, as
\begin{align}
	h^{\mathrm{TT}}_{jk}
	=\begin{pmatrix}
		0 & 0 & 0\\
		0 & h_+ & h_\times\\
		0 & h_\times & -h_+
	\end{pmatrix}
	=\frac{1}{2}
	\begin{pmatrix}
		0 & 0 & 0\\
		0 &
		\bar{h}^{\Theta\Theta}-\bar{h}^{\Phi\Phi} &
		2\bar{h}^{\Theta\Phi}\\
		0 &
		2\bar{h}^{\Theta\Phi} &
		\bar{h}^{\Phi\Phi}-\bar{h}^{\Theta\Theta}
	\end{pmatrix}
	\label{eq:oe-tt-polarizations}
\end{align}
with
\begin{align}
	\bar{h}^{\Theta\Phi}={}&\cos\Theta\left[
	-\frac{1}{2}\sin 2\Phi\,\bar{h}_{xx}
	+\cos 2\Phi\,\bar{h}_{xy}
	+\frac{1}{2}\sin 2\Phi\,\bar{h}_{yy}\right]\notag\\
	&+\sin\Theta\left(
	\sin\Phi\,\bar{h}_{xz}
	-\cos\Phi\,\bar{h}_{yz}\right),
	\label{eq:oe-projected-cross}\\[6pt]
	\bar{h}^{\Theta\Theta}={}&
	\cos^2\Theta\left(
	\cos^2\Phi\,\bar{h}_{xx}
	+\sin 2\Phi\,\bar{h}_{xy}
	+\sin^2\Phi\,\bar{h}_{yy}\right)\notag\\
	&+\sin^2\Theta\,\bar{h}_{zz}-\sin 2\Theta\left(
	\cos\Phi\,\bar{h}_{xz}
	+\sin\Phi\,\bar{h}_{yz}\right),
	\label{eq:oe-projected-polar}\\[6pt]
	\bar{h}^{\Phi\Phi}={}&
	\sin^2\Phi\,\bar{h}_{xx}
	-\sin 2\Phi\,\bar{h}_{xy}
	+\cos^2\Phi\,\bar{h}_{yy}
	\label{eq:oe-projected-azimuthal}
\end{align}
With these projection relations, we need only evaluate Eq.~\eqref{eq:oe-multipolar-waveform} to obtain the two GW polarizations in the TT gauge.

\subsection{Evolution Driven by Gravitational Radiation}
The inspiral is driven by the orbit-averaged GW fluxes. In the standard NK approach, the orbital evolution is modeled using a hybrid prescription that combines relativistic geodesic motion with approximate post-Newtonian (PN) fluxes~\cite{glampedakisApproximatingInspiralTest2002}. The accuracy of these fluxes can be further improved by fitting to numerical results obtained by solving the Teukolsky equation~\cite{gairImprovedApproximateInspirals2006}. To treat all the models within a common framework, inspired by the approaches of Dai et al.~\cite{daiExtremeMassRatio2024} and Xia et al.~\cite{xiaProbingKalbRamondField2025}, we adopt a simpler prescription applicable to all the models considered here: expand the orbital equations in the far field through order $p^{-3}$ and evaluate the GW fluxes in the quadrupole approximation. We refer to the resulting expressions as the third-order far-field fluxes.

In the quadrupole approximation, the orbit-averaged rates of orbital energy and angular momentum loss due to GW emission are given by~\cite{petersGravitationalRadiationPoint1963,petersGravitationalRadiationMotion1964}
\begin{align}
	&\left\langle\frac{\mathrm{d}\hat{E}}{\mathrm{d}t}\right\rangle
	=-\frac{G}{5c^5}
	\left\langle
	\dddot{q}_{mn}\dddot{q}_{mn}
	-\frac{1}{3}\dddot{q}\,\dddot{q}
	\right\rangle
	\label{eq:oe-quadrupole-energy-loss}\\
	&\left\langle\frac{\mathrm{d}\hat{L}^i}{\mathrm{d}t}\right\rangle
	=-\frac{2G}{5c^5}\epsilon^{ijk}
	\left\langle
	\ddot{q}_{jm}\dddot{q}_{km}
	\right\rangle
	\label{eq:oe-quadrupole-angular-loss}
\end{align}
where $q_{ij}$ is the mass quadrupole moment defined in Eq.~\eqref{eq:oe-multipole}, $q=q_{mm}$ is its trace, and $\epsilon^{ijk}$ is the Levi-Civita symbol. Angle brackets denote an orbital average.

To expand the orbital equations in BL coordinate time, Eq.~\eqref{eq:oe-time-denominator}, through order $p^{-3}$, with a remainder of order $\mathcal{O}(p^{-7/2})$, we first expand the specific energy and azimuthal angular momentum as
\begin{align}
	\mathcal{E}&=E_0+\frac{E_1}{p}+\frac{E_2}{p^2}+\frac{E_3}{p^{5/2}}+\mathcal{O}(p^{-3})
	\label{eq:oe-energy-expansion}\\
	\mathcal{L}_z&=L_0\sqrt{p}+\frac{L_1}{\sqrt{p}}+\frac{L_2}{p}+\mathcal{O}(p^{-3/2})
	\label{eq:oe-angular-momentum-expansion}
\end{align}
where $E_0,\ldots,E_3$ and $L_0,\ldots,L_2$ are model-dependent expansion coefficients. Substituting these expansions into Eq.~\eqref{eq:oe-time-denominator}, we obtain the following orbital equations through order $p^{-3}$,
\begin{align}
	\frac{\mathrm{d}\xi}{\mathrm{d}T}&=w=\frac{w_0}{p^{3/2}}+\frac{w_1}{p^{5/2}}+\frac{w_2}{p^3}+\mathcal{O}(p^{-7/2})
	\label{eq:oe-far-field-polar-rate}\\
	\frac{\mathrm{d}\phi}{\mathrm{d}T}&=\Omega+w\frac{x}{1-(1-x^2)\cos^2\xi}\notag\\
	&=\frac{w_3}{p^3}+w\frac{x}{1-(1-x^2)\cos^2\xi}+\mathcal{O}(p^{-7/2})
	\label{eq:oe-far-field-azimuthal-rate}
\end{align}
For the spherical orbits considered here, $w$ and $\Omega=w_3/p^3$ correspond to the polar frequency $\Omega_\theta$ and the precession frequency $\Omega_\phi-\Omega_\theta$, respectively, at the retained order. The model-dependent coefficients $w_0,\ldots,w_3$ are given explicitly in Appendix~\ref{app:far-field-coefficients}. Note that, for the cored-NFW model, the logarithmic dependence of $\mu_{\mathrm{cNFW}}(p)$ introduces additional logarithmic factors in the far-field expansions. In particular, the remainder in Eq.~\eqref{eq:oe-energy-expansion} is of order $\mathcal{O}[(\ln p/p)^3]$.

Using the far-field orbital equations and the Cartesian mapping in Eq.~\eqref{eq:oe-cartesian-mapping}, we evaluate the time derivatives of the mass quadrupole moment. Substituting them into Eqs.~\eqref{eq:oe-quadrupole-energy-loss} and \eqref{eq:oe-quadrupole-angular-loss} and averaging over one polar period at fixed $p$ and $x$, we obtain
\begin{align}
	\left\langle\frac{\mathrm{d}\mathcal{E}}{\mathrm{d}T}\right\rangle
	={}&-\frac{m}{M}\frac{1}{160}p^4\Bigl(1024w^6+9600w^4\Omega^2\notag\\[0.5em]
	&+8700w^2\Omega^4+663\Omega^6+16w\Omega\left(384w^4+1160w^2\Omega^2\right.\notag\\[0.5em]
	&\left.+339\Omega^4\right)x+4\Omega^2\left(1440w^4+1620w^2\Omega^2\right.\notag\\[0.5em]
	&\left.+79\Omega^4\right)(2x^2-1)+240w\Omega^3\left(8w^2+3\Omega^2
	\right)(4x^3-3x)\notag\\[0.5em]
	&+45\Omega^4\left(4w^2+\Omega^2	\right)(8x^4-8x^2+1)\Bigr)
	\label{eq:oe-averaged-energy-flux}\\
	\left\langle\frac{\mathrm{d}\mathcal{L}_z}{\mathrm{d}T}\right\rangle
	={}&-\frac{m}{M}\frac{1}{160}p^4\Bigl(8w\left(
	128w^4+1160w^2\Omega^2+565\Omega^4\right)x\notag\\[0.5em]
	&+\Omega\Bigl(3200w^4+5800w^2\Omega^2+663\Omega^4\notag\\[0.5em]
	&+4\left(480w^4+1080w^2\Omega^2+79\Omega^4\right)(2x^2-1)\notag\\[0.5em]
	&+120w^2\Omega^2(8x^4-8x^2+1)+45\Omega^4(8x^4-8x^2+1)\notag\\[0.5em]
	&+120w\Omega\left(8w^2+5\Omega^2\right)(4x^3-3x)\Bigr)\Bigr)
	\label{eq:oe-averaged-angular-momentum-flux}
\end{align}
Equations~\eqref{eq:oe-averaged-energy-flux} and \eqref{eq:oe-averaged-angular-momentum-flux} give the rates of change of the dimensionless specific orbital energy and azimuthal angular momentum, respectively. In the Kerr case, taking the fitted hybrid flux as a reference, the accuracy of our third-order far-field energy flux over the range of $p$ considered here lies between that of the Ryan 1.5PN flux~\cite{ryanEffectGravitationalRadiation1995} and that of the 2PN flux of Gair and Glampedakis~\cite{gairImprovedApproximateInspirals2006}. At larger orbital radii, however, the deviation of our energy flux from the fitted hybrid flux decreases more slowly than those of the two PN fluxes. This behavior may be related to both the truncation of the orbital equations at order $p^{-3}$ and the quadrupole approximation used in the flux calculation. Since even small differences in the fluxes can lead to appreciable phase differences over a long inspiral, we further investigate their effects on the resulting waveforms in Sec.~\ref{sec:errors}.

In Kerr spacetime, spherical orbits have been shown to remain spherical under adiabatic radiation reaction~\cite{kennefickRadiationreactioninducedEvolutionCircular1996}. We assume that this property also holds for the Kerr-like spacetimes considered here. Following Hughes ~\cite{hughesEvolutionCircularNonequatorial2000}, we can then express the evolution of the Carter constant in terms of the orbit-averaged energy and angular momentum fluxes. Requiring the constant-radius conditions in Eq.~\eqref{eq:oe-spherical-conditions} to hold throughout the inspiral gives
\begin{align}
	\left.\frac{\mathrm{d}\mathcal{R}}{\mathrm{d}T}\right|_{R_{0}}=0,\qquad
	\frac{\mathrm{d}}{\mathrm{d}T}\left(\left.\frac{\partial\mathcal{R}}{\partial R}\right|_{R_0}\right)=0
	\label{eq:oe-spherical-evolution-conditions}
\end{align}
Keeping the radial function $\Delta_i(R)$ arbitrary and solving Eq.~\eqref{eq:oe-spherical-evolution-conditions} for $\langle\dot{Q}\rangle$ and $\dot{R}_0$, we obtain
\begin{align}
	\langle\dot{Q}\rangle&=-\frac{C_{11}}{d}\left\langle\dot{\mathcal{E}}\right\rangle
	-\frac{C_{12}}{d}\left\langle\dot{\mathcal{L}}_z\right\rangle
	\notag\\
	\dot{R}_0&=-\frac{C_{21}}{d}\left\langle\dot{\mathcal{E}}\right\rangle
	-\frac{C_{22}}{d}\left\langle\dot{\mathcal{L}}_z\right\rangle
	\label{eq:oe-adiabatic-evolution}
\end{align}
Here and below, overdots denote derivatives with respect to the dimensionless BL coordinate time $T$. The explicit expressions for $C_{11}$, $C_{12}$, $C_{21}$, $C_{22}$, and $d$ are given in Appendix~\ref{app:adiabatic-coefficients}.

We also allow the orbital inclination to evolve. Requiring the polar turning-point condition to hold throughout the inspiral gives~\cite{hughesAdiabaticWaveformsExtreme2021}
\begin{align}
	\frac{\mathrm{d}}{\mathrm{d}T}\Theta(\theta_{\mathrm{min}})=0
	\label{eq:oe-polar-turning-point-evolution}
\end{align}
Using Eqs.~\eqref{eq:oe-inclination} and \eqref{eq:oe-carter-orbital} and solving Eq.~\eqref{eq:oe-polar-turning-point-evolution} for $\mathrm{d}x/\mathrm{d}T$, we obtain
\begin{align}
	\frac{\mathrm{d}x}{\mathrm{d}T}
	={}&\frac{1-x^2}
	{2\left[Q-\chi^2(1-x^2)^2(1-\mathcal{E}^2)\right]}
	\notag\\
	&\times\Bigl\{2\sqrt{1-x^2}
	\sqrt{Q-\chi^2(1-\mathcal{E}^2)(1-x^2)}
	\,\left\langle\dot{\mathcal{L}}_z\right\rangle
	\notag\\
	&-2\chi^2\mathcal{E}x(1-x^2)
	\left\langle\dot{\mathcal{E}}\right\rangle-x\langle\dot{Q}\rangle\Bigr\}
	\label{eq:oe-inclination-evolution}
\end{align}
With $\langle\dot{Q}\rangle$ given by Eq.~\eqref{eq:oe-adiabatic-evolution}, the evolution of the orbital inclination is thus fully determined. Together with the geodesic equations, these evolution equations allow us to compute the inspiral trajectories and construct the corresponding NK waveforms for all the models within a unified framework.
\par
\onecolumngrid
\vspace{12pt}
\noindent\begin{minipage}[b]{\textwidth}
	\centering
	\includegraphics[width=\textwidth]{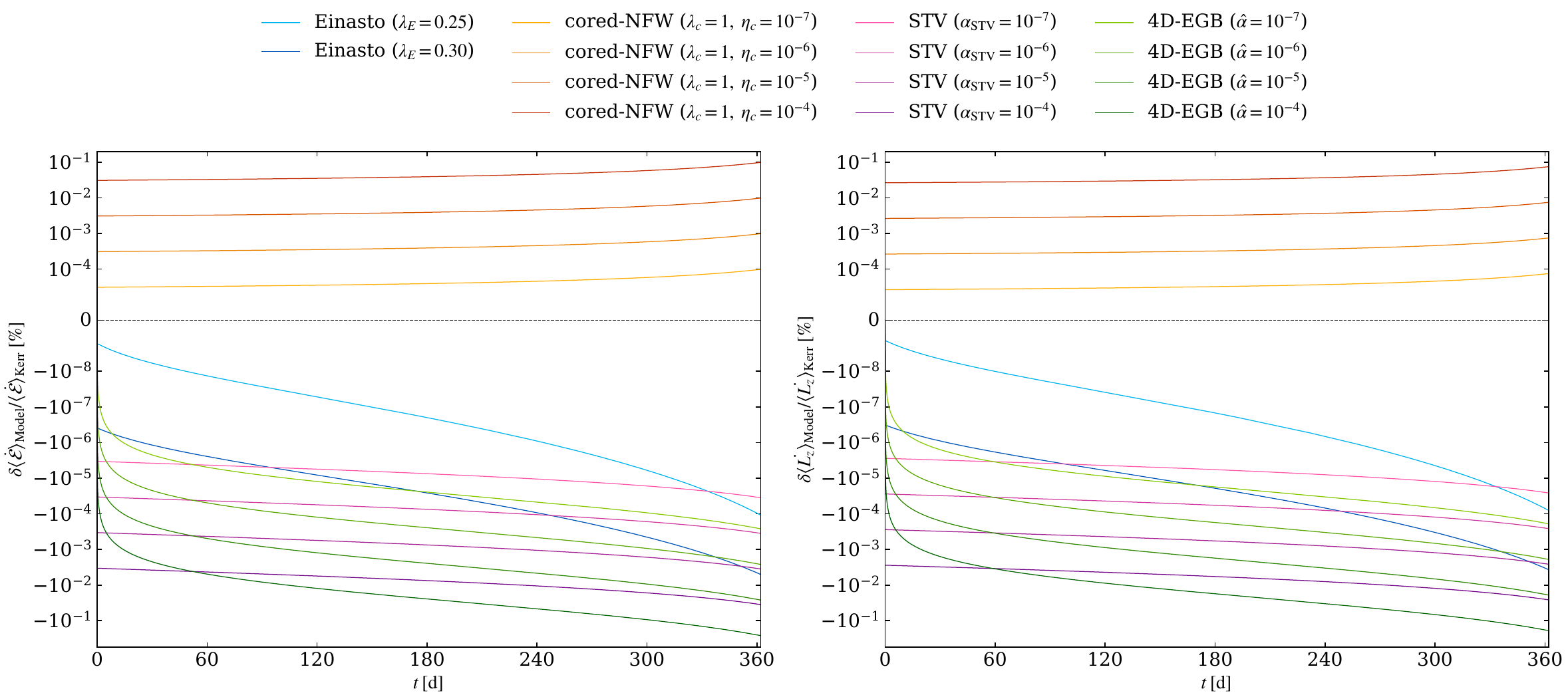}
	\captionof{figure}{Relative deviations of the orbit-averaged energy flux (left) and azimuthal angular-momentum flux (right) from Kerr. The fluxes are compared at the same elapsed time along the respective inspirals. Positive and negative values indicate larger and smaller flux magnitudes than in Kerr, respectively. The vertical axes use logarithmic scaling. }
	\label{fig:results-fluxes}
\end{minipage}
\par
\vspace{12pt}
\twocolumngrid
\section{RESULTS}
\label{sec:result}
In this section, we compare the orbital evolution and waveforms in Kerr and Kerr-like spacetimes. We consider a central SMBH with mass $M=10^6M_\odot$ and dimensionless spin $\chi=0.5$. The mass of the secondary is taken to be $m=10M_\odot$, corresponding to a mass ratio of $m/M=10^{-5}$. For all the models, the inspiral starts from an initial orbit with $p_i=9$ and $x_i=0.5$ and terminates at $p_f=6.5$. We take the GW propagation direction toward the observer to be $(\Theta,\Phi)=(\pi/3,0)$ and the source--observer distance to be $D=1\,\mathrm{Gpc}$. The model parameters are chosen as follows.

\noindent (i) \textbf{Dark matter}. As discussed above, the Einasto model requires a sufficiently small characteristic scale for the existence of an event horizon. To ensure that the central black hole is nonextremal, we choose $\lambda_E\leq0.3$. For the cored-NFW model, the derivation of the third-order far-field fluxes requires $\lambda_c/p\ll1$, and we therefore choose $\lambda_c\leq1$. We further choose $\eta\leq10^{-3}$ to allow for distinguishable DM-induced deviations from Kerr while keeping the halo density in Eq.~\eqref{eq:cnfw-density} as low as possible.

\noindent (ii) \textbf{Modified gravity}. Using the static, spherically symmetric metrics, we estimate the constraints on the deformation parameters from the supplementary perihelion precession of Mercury. Adopting the bound of $1.05\,\mathrm{mas\,century^{-1}}$ reported by Fienga et al.~\cite{fiengaTestsGRINPOP15a2016}, we obtain $\alpha_{\mathrm{STV}}\lesssim1.47\times10^{-4}$ and $\hat{\alpha}\lesssim1.70\times10^{-4}$, with the latter normalized to the central black hole mass $M=10^6M_\odot$. To investigate whether EMRIs can provide stronger constraints than Solar System tests, we start from $10^{-4}$ for each deformation parameter and progressively decrease its value until the deviations from Kerr are no longer distinguishable in either the orbital evolution or the gravitational waveforms.
\par
\onecolumngrid
\vspace{12pt}
\noindent\begin{minipage}[b]{\textwidth}
	\centering
	\includegraphics[width=\textwidth]{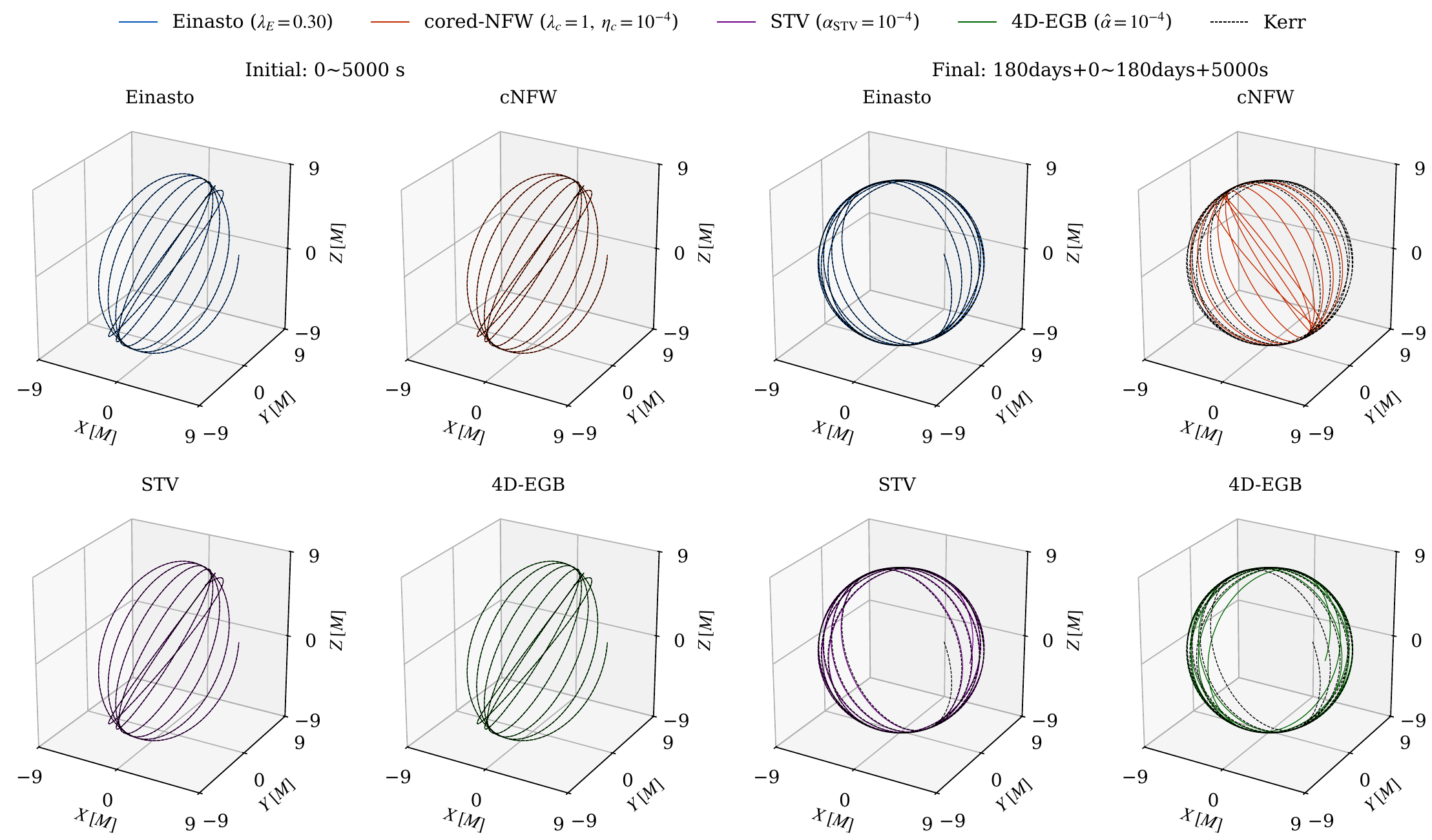}
	\captionof{figure}{Cartesian trajectories of the secondary over two $5000\,\mathrm{s}$ intervals beginning at $t=0$ (left two columns) and $t=180\,\mathrm{d}$ (right two columns). The colored solid curves represent the four deformed Kerr spacetimes, and the black dashed curves represent Kerr.}
	\label{fig:results-trajectories}
\end{minipage}
\par
\vspace{12pt}
\twocolumngrid
\subsection{Inspiral and Dephasing}
We first investigate the evolution of the orbit-averaged GW fluxes driving the inspiral in the different models. As the inspiral proceeds, the magnitudes of both the energy and azimuthal angular momentum fluxes, given by Eqs.~\eqref{eq:oe-averaged-energy-flux} and \eqref{eq:oe-averaged-angular-momentum-flux}, increase continuously in all the models. To illustrate their differences more clearly, Fig.~\ref{fig:results-fluxes} shows the relative deviations of these fluxes from their Kerr counterparts as functions of the elapsed inspiral time. In general, the deviations increase in magnitude as the inspiral proceeds. Even at the end of the common evolution interval, the largest relative deviations in the energy and angular momentum fluxes are only approximately $0.26\%$ and $0.19\%$, respectively. By comparing the fluxes at the same elapsed inspiral time, we capture the overall differences in their evolution throughout the inspiral in the different spacetimes. This is particularly evident in the 4D-EGB model, which exhibits the largest flux deviations from Kerr among the cases considered here, despite having identical third-order far-field fluxes at fixed orbital parameters. These deviations arise entirely from the differences in orbital evolution induced by the background geometry.

A notable feature is that the flux magnitudes in the cored-NFW model are larger than those in Kerr, whereas both modified-gravity models, STV and 4D-EGB, exhibit smaller flux magnitudes. The Einasto model also exhibits smaller flux magnitudes than Kerr, but its deviations display a distinct evolutionary behavior, remaining extremely small during the early inspiral and increasing rapidly toward the end. We speculate that this behavior is related to the nature of the Einasto spacetime considered here, in which the DM distribution itself constitutes the source of the central black hole. From a phenomenological perspective, its influence on the inspiral may therefore differ from that of both external DM halos and modified gravity.

The combined effects of the background geometry and GW fluxes on the inspiral are illustrated by the orbital trajectories in Fig.~\ref{fig:results-trajectories}. For the parameter values shown, the trajectories in all four models nearly coincide with their Kerr counterparts during the first $5000\,\mathrm{s}$.After $180$ days of evolution, deviations from Kerr have accumulated in all four models, although those in the Einasto model remain much less pronounced.

The flux differences discussed above suggest that the cored-NFW and modified-gravity models may exhibit opposite trends in their orbital evolution. This behavior is indeed observed in the evolution of $p$ and $x$, as shown in Fig.~\ref{fig:results-orbital-parameters}. As the semilatus rectum decreases from $p_i=9$ to $p_f=6.5$, the inclination parameter $x$ decreases only slightly, from $0.5$ to approximately $0.4966$. As shown in the right panels, at the same elapsed inspiral time, both $p$ and $x$ are smaller in the cored-NFW model than in Kerr, whereas the opposite holds for STV and 4D-EGB; The Einasto model follows the latter trend, with much smaller deviations from Kerr. Moreover, the absolute deviations in $x$ are approximately three orders of magnitude smaller than those in $p$.
\par
\onecolumngrid
\vspace{12pt}
\noindent\begin{minipage}[b]{\textwidth}
	\centering
	\includegraphics[width=\textwidth]{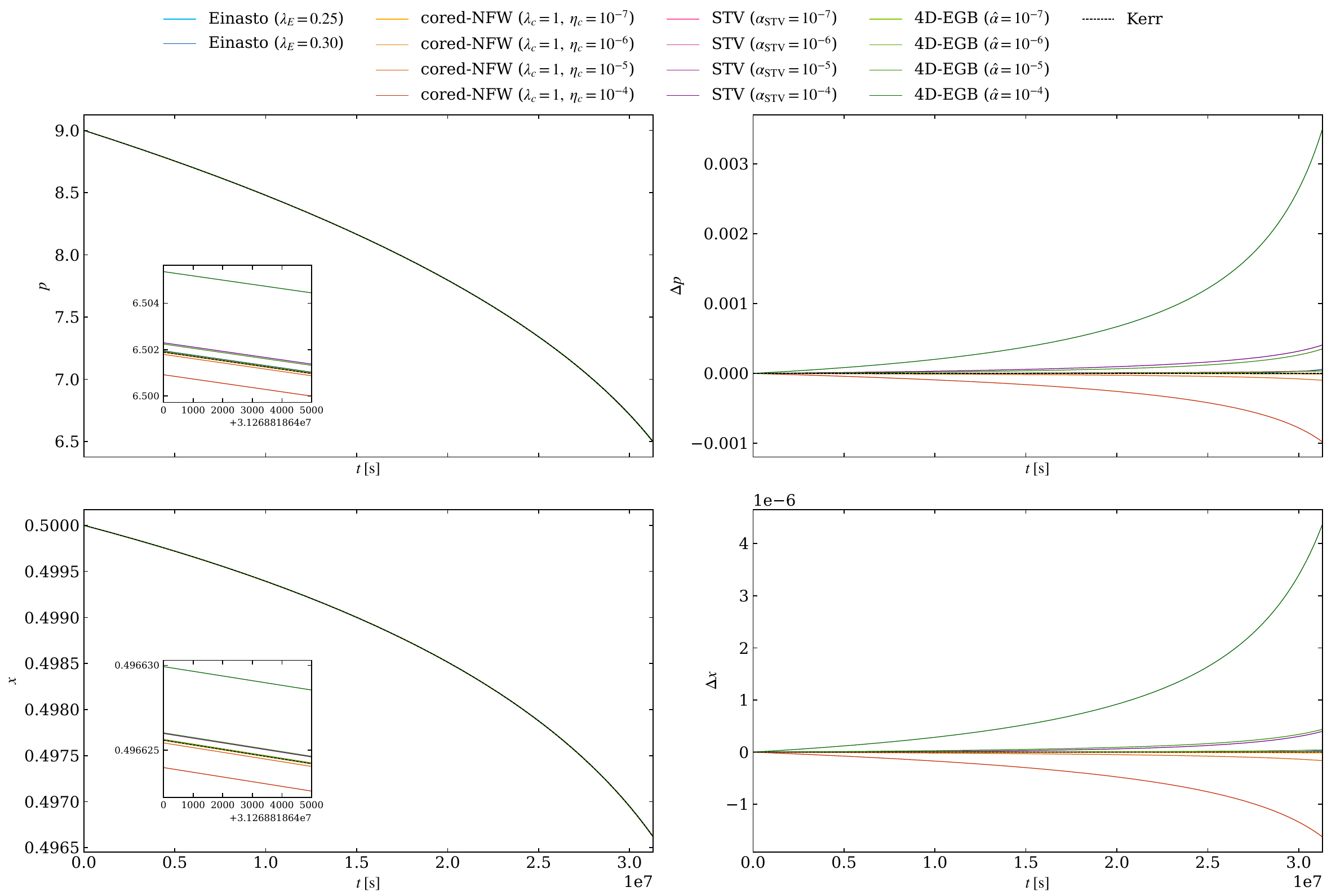}
	\captionof{figure}{Evolution of the semi-latus rectum $p$ (upper row) and inclination parameter $x=\cos\iota$ (lower row) for initial orbit \((p_{i}=9,x=0.5)\). The corresponding differences relative to Kerr are $\Delta p=p_{\mathrm{DM/MOG}}-p_{\mathrm{Kerr}}$ and $\Delta x=x_{\mathrm{DM/MOG}}-x_{\mathrm{Kerr}}$, at the same elapsed inspiral time.}
	\label{fig:results-orbital-parameters}
\end{minipage}
\par
\begin{figure}[!tb]
	\centering
	\includegraphics[width=\columnwidth]{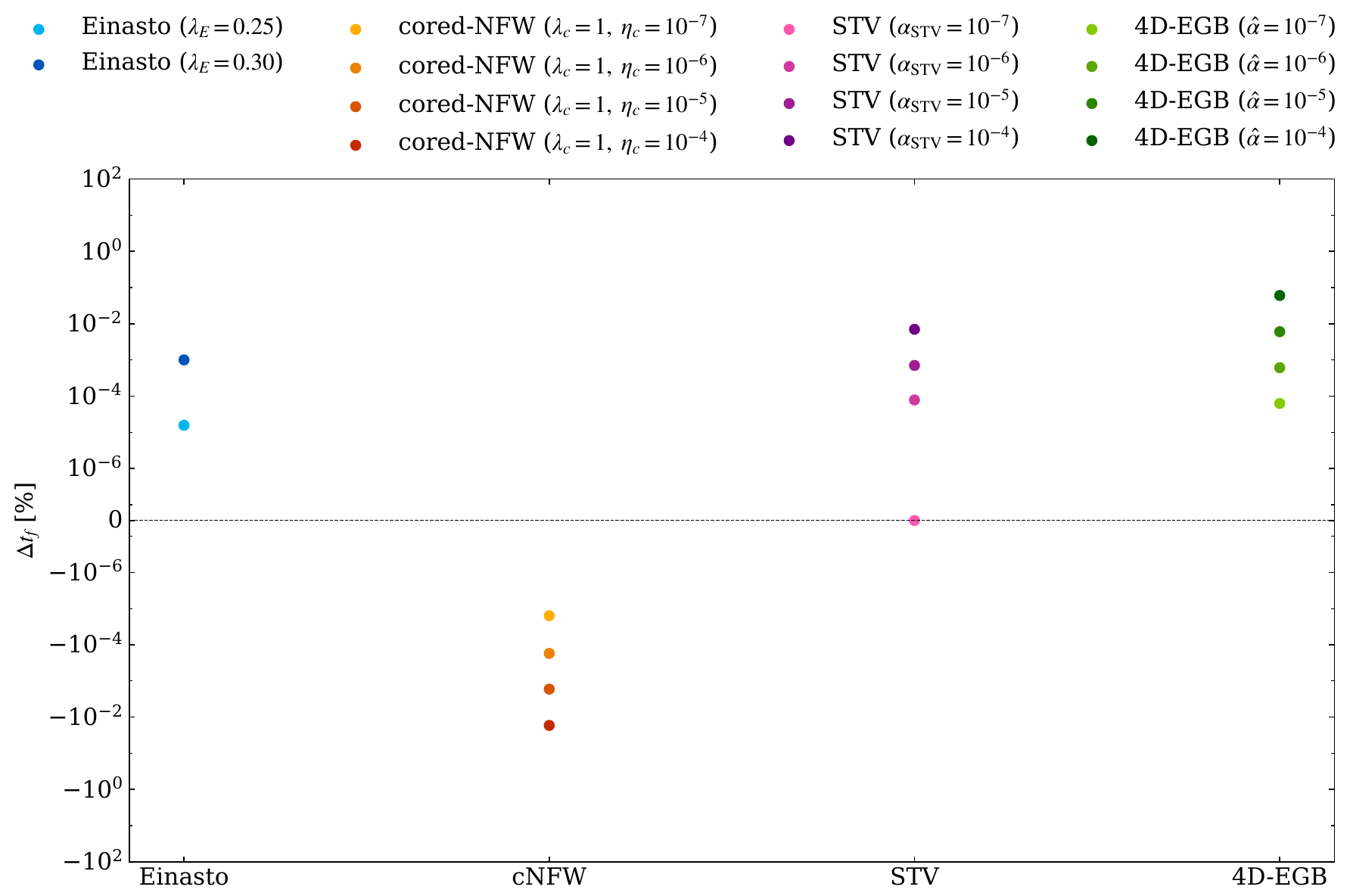}
	\caption{Percentage difference in the inspiral duration relative to Kerr, as defined in Eq.~\eqref{eq:results-duration-difference}, for the evolution from $p_i=9$ to $p_f=6.5$. Positive and negative values correspond to longer and shorter inspiral durations, respectively. The vertical axis uses a symmetric logarithmic scale.}
	\label{fig:results-duration}
\end{figure}

\vspace{12pt}
\twocolumngrid
The comparisons above are made at the same elapsed inspiral time. We next compare the inspiral durations over the same orbital interval, from $p_i=9$ to $p_f=6.5$, to examine the differences in the overall inspiral rate. Figure~\ref{fig:results-duration} shows the percentage difference in the inspiral duration relative to Kerr, defined as
\begin{align}
	\Delta t_f=\frac{t_f^{\mathrm{DM/MOG}}-t_f^{\mathrm{Kerr}}}{t_f^{\mathrm{Kerr}}}\times100\%.
	\label{eq:results-duration-difference}
\end{align}
For the cored-NFW model with $\eta=10^{-4}$, the inspiral duration decreases by approximately $0.0169\%$. In comparison, it increases by $0.00101\%$ for Einasto with $\lambda_E=0.30$, $0.00704\%$ for STV with $\alpha_{\mathrm{STV}}=10^{-4}$, and $0.0606\%$ for 4D-EGB with $\hat{\alpha}=10^{-4}$. When $\lambda_E=0.20$ for Einasto, $\lambda_c\eta=10^{-7}$ for cored-NFW, $\alpha_{\mathrm{STV}}=10^{-7}$ for STV, and $\hat\alpha=10^{-8}$ for 4D-EGB, the differences in the inspiral duration become comparable to or smaller than the temporal resolution of our numerical calculations, the four models are also indistinguishable from Kerr in our orbital and waveform analyses.

Although the differences in the inspiral duration are relatively small, even slight deviations in the orbit-averaged azimuthal frequencies can accumulate over a large number of orbital cycles and lead to substantial orbital dephasing. We define the orbital dephasing relative to Kerr as
\begin{align}
	\Delta\Phi(T)=\int_{T_0}^{T}\left[\Omega_\phi^{\mathrm{DM/MOG}}(T')-\Omega_\phi^{\mathrm{Kerr}}(T')\right]\mathrm{d}T'.
	\label{eq:results-orbital-dephasing}
\end{align}
Here, $\Omega_\phi^{\mathrm{DM/MOG}}$ and $\Omega_\phi^{\mathrm{Kerr}}$ are the orbit-averaged azimuthal frequencies in BL coordinate time defined in Eq.~\eqref{eq:oe-BL-frequency}, evaluated along the Kerr-like and Kerr inspirals, respectively. The dephasing is evaluated over the common evolution interval $T_0\leq T\leq T_{\mathrm{com}}$, where $T_0$ is the common initial time and $T_{\mathrm{com}}=\min(T_f^{\mathrm{DM/MOG}},T_f^{\mathrm{Kerr}})$ is the earlier of the two inspiral end times.
\begin{figure}[!tb]
	\centering
	\includegraphics[width=\columnwidth]{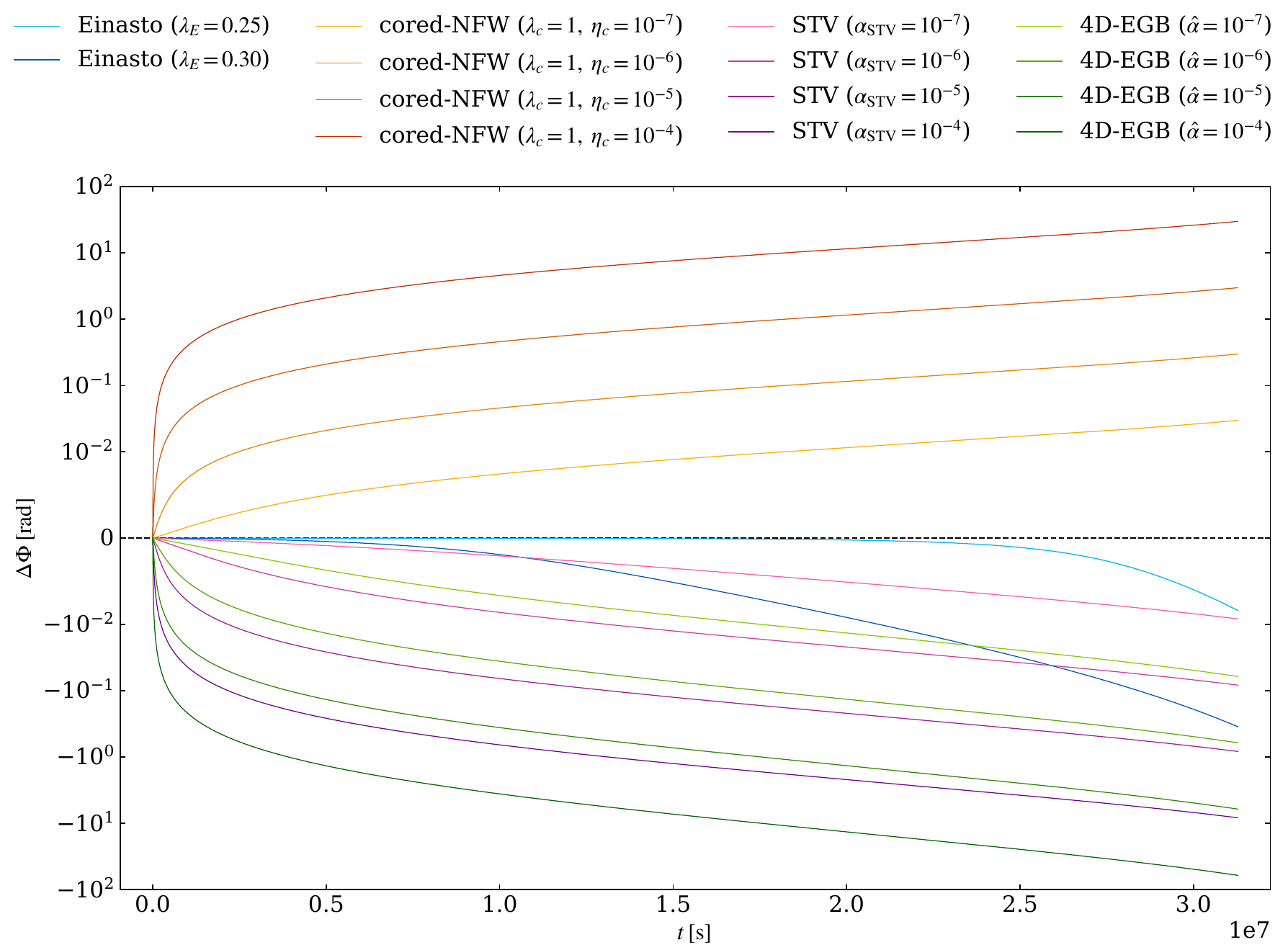}
	\caption{Accumulated orbital dephasing relative to Kerr, as defined in Eq.~\eqref{eq:results-orbital-dephasing}. Each curve extends to the latest common time $T_{\mathrm{com}}$ of the corresponding inspiral and the Kerr reference. Positive and negative values indicate a phase advance and a phase lag, respectively. The vertical axis uses an inverse hyperbolic sine scale.}
	\label{fig:results-dephasing}
\end{figure}
Figure~\ref{fig:results-dephasing} shows the accumulated orbital dephasing as a function of the elapsed inspiral time. Relative to Kerr, the cored-NFW model exhibits a phase advance, whereas STV and 4D-EGB exhibit a phase lag. Despite the opposite signs of $\Delta\Phi$, its absolute value exhibits similar growth trends in all three models. Moreover, within the parameter ranges considered here, the accumulated dephasing at $T_{\mathrm{com}}$ scales approximately linearly with the deformation parameter in each of these models. As the respective deformation parameters increase from $10^{-7}$ to $10^{-4}$, $\Delta\Phi(T_{\mathrm{com}})$ increases from $0.0299$ to $29.9\,\mathrm{rad}$ for cored-NFW, from $-0.00822$ to $-8.22\,\mathrm{rad}$ for STV, and from $-0.0608$ to $-60.7\,\mathrm{rad}$ for 4D-EGB.

The Einasto model also exhibits a phase lag but displays a distinct growth pattern. Consistent with the evolution of the GW flux deviations, $\Delta\Phi$ increases slowly during the early inspiral and grows rapidly toward the end, with the vast majority of the dephasing accumulating during the second half of the inspiral. This behavior may be attributed to the highly concentrated DM distribution in the Einasto model, whose effects on the background geometry become increasingly pronounced as the secondary approaches the central black hole. For $\lambda_E=0.25$ and $0.30$, the accumulated dephasing at $T_{\mathrm{com}}$ are approximately $-0.00612$ and $-0.349\,\mathrm{rad}$, respectively, the former is comparable to that of STV with $\alpha_{\mathrm{STV}}=10^{-7}$. For all the cases considered here, the orbital dephasing has the opposite sign to $\Delta p$. At the same elapsed time, a faster inspiral reaches a smaller orbital radius and exhibits a higher orbit-averaged azimuthal frequency, thereby accumulating a larger phase advance relative to Kerr according to Eq.~\eqref{eq:results-orbital-dephasing}.

\subsection{Waveforms and Mismatch}
Figure~\ref{fig:results-waveforms} shows the two EMRIs waveform polarizations, $h_+$ and $h_\times$. For the largest model parameters considered here, the waveforms nearly coincide with their Kerr counterparts at the beginning of the inspiral. After one year of evolution, however, visible deviations from Kerr appear in all four models, consistent with the accumulated orbital dephasing discussed above.

To quantify the waveform differences, we calculate the mismatch between the plus polarizations. For two waveforms $h_1$ and $h_2$, the overlap maximized over a relative time shift is defined as
\begin{align}
	\mathcal{O}_{\max}(h_1,h_2)=
	\frac{\displaystyle\max_{\tau}(h_1|h_2 e^{-2\pi\mathrm{i}f\tau})}
	{\sqrt{(h_1|h_1)(h_2|h_2)}}
	\label{eq:results-maximized-overlap}
\end{align}
Here, $\widetilde h_i(f)$ denotes the Fourier transform of $h_i(t)$, and the inner product is defined as
\begin{align}
    (h_1|h_2)=4\operatorname{Re}\int_0^\infty
    \frac{\widetilde h_1(f)\widetilde h_2^*(f)}{S_n(f)}\,\mathrm{d}f.
    \label{eq:results-noise-inner-product}
\end{align}
The factor $e^{-2\pi\mathrm{i}f\tau}$ accounts for the relative time shift $h_2(t-\tau)$, and maximizing over $\tau$ removes the relative timing offset between the two waveforms. We adopt the one-sided noise power spectral density of LISA ~\cite{daiExtremeMassRatio2024}
\begin{align}
	S_{n}(f)&=\frac{S_{x}}{L^{2}}\notag\\
	&+\frac{2 S_{a}\left[1+\cos^{2}(2\pi f\frac{L}{c})\right]}{(2\pi f)^{4}L^{2}}\left[1+\frac{4\times 10^{-4}\mathrm{Hz}}{f}\right]
	\label{eq:results-noise-psd}
\end{align}
where $\sqrt{S_a}=3\times10^{-15}\,\mathrm{m}\,\mathrm{s}^{-2}/\mathrm{Hz}^{1/2}$ is the acceleration-noise amplitude spectral density, $\sqrt{S_x}=1.5\times10^{-11}\,\mathrm{m}/\mathrm{Hz}^{1/2}$ is the displacement-noise amplitude spectral density, and $L=2.5\times10^6\,\mathrm{km}$ is the LISA arm length. The mismatch is then defined as
\begin{align}
	\mathcal{M}=1-\mathcal{O}_{\max}(h_1,h_2)
	\label{eq:results-mismatch}
\end{align}
Since our primary aim is to investigate the differences between the waveforms themselves, we neither add a noise realization nor include the LISA time-delay interferometry (TDI) response. We adopt a mismatch threshold of $\mathcal{M}=10^{-3}$~\cite{ziProbingBeyondvacuumGeneral2026} and regard two waveforms as distinguishable when their mismatch exceeds this threshold.

Figure~\ref{fig:results-mismatch} compares the waveform mismatches relative to Kerr over observation durations of $1$--$6$ months (left panel) and those between different models after twelve months of observation (right panel). Here, one month corresponds to $30\,\mathrm{d}$.
\par
\onecolumngrid
\vspace{12pt}
\noindent\begin{minipage}[b]{\textwidth}
	\centering
	\includegraphics[width=\textwidth]{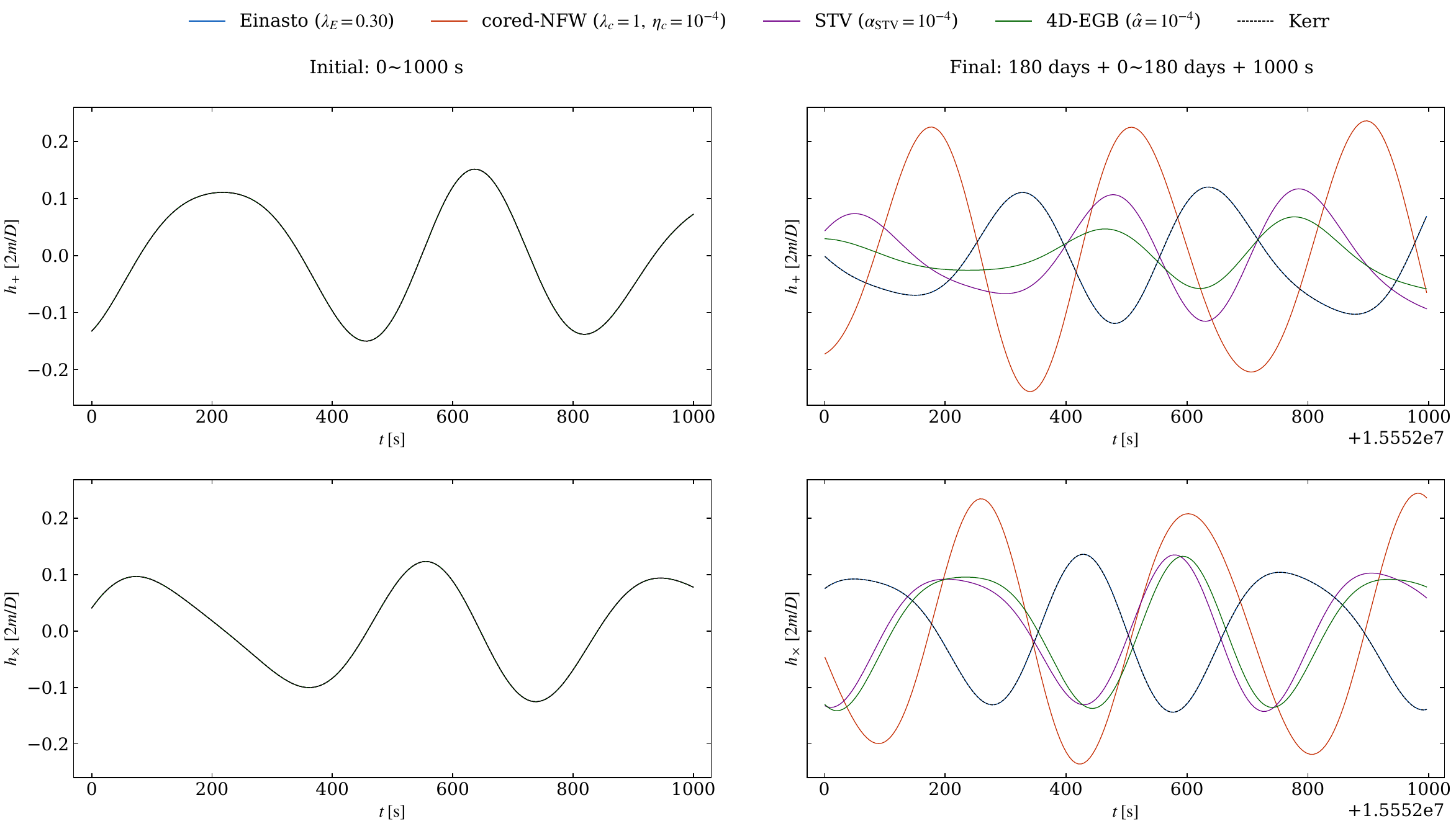}
	\captionof{figure}{The two GW polarizations, $h_+$ (upper row) and $h_\times$ (lower row), in units of $2Gm/(Dc^2)$. The left and right panels show $1000\,\mathrm{s}$ intervals beginning at $t=0$ and $t=180\,\mathrm{d}$, respectively. The GW propagation direction is specified by $(\Theta,\Phi)=(\pi/3,0)$, and the source distance is $D=1\,\mathrm{Gpc}$.}
	\label{fig:results-waveforms}
\end{minipage}
\par
\vspace{12pt}
\twocolumngrid
\par
\onecolumngrid
\vspace{12pt}
\noindent\begin{minipage}[b]{\textwidth}
\centering
\includegraphics[width=\textwidth]{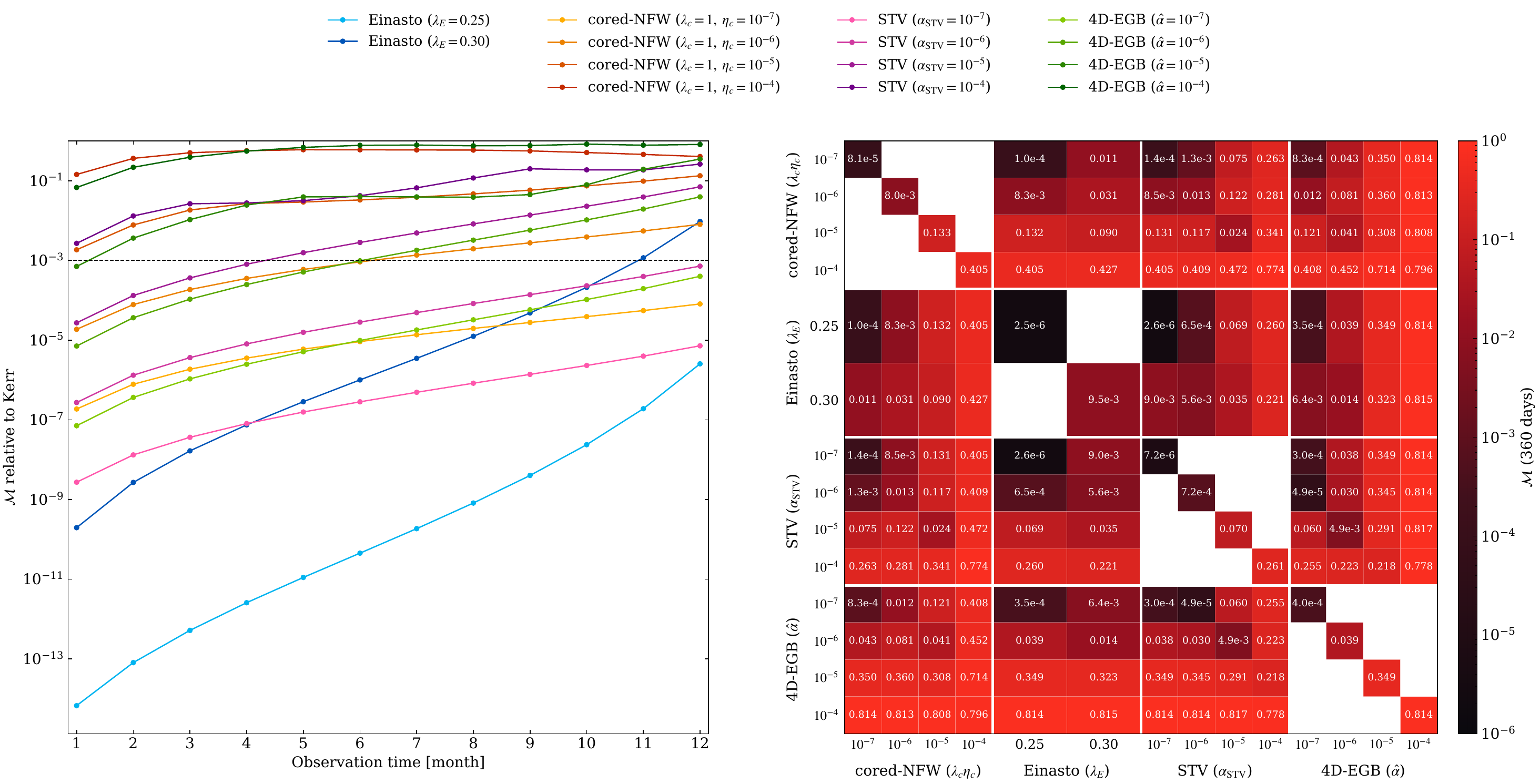}
\captionof{figure}{Waveform mismatches calculated using the $h_+$ polarization. Left panel: mismatches relative to Kerr with 360 days observation duration. The black dashed line marks the adopted threshold $\mathcal{M}=10^{-3}$. Right panel: pairwise mismatches after twelve months of observation ($360\,\mathrm{d}$). The diagonal entries give the mismatch of each waveform relative to Kerr, while the off-diagonal entries give the mismatches between different models. The color scale is logarithmic.}
\label{fig:results-mismatch}
\end{minipage}
\par
\vspace{12pt}
\twocolumngrid

In general, the mismatch relative to Kerr increases with both the observation duration and the model parameter, although its growth becomes nonmonotonic for some larger parameter values. The Einasto model exhibits a distinct behavior, consistent with its orbital dephasing. Its mismatch remains small during most of the inspiral but increases rapidly at late times. For $\lambda_E=0.30$, the mismatch first exceeds the threshold at eleven months and reaches approximately $9.46\times10^{-3}$ at twelve months.As shown in the right panel of Fig.~\ref{fig:results-mismatch}, the pairwise mismatches generally increase with the model parameters. Models exhibiting opposite trends in their orbital evolution relative to Kerr generally produce larger mutual mismatches. For STV and 4D-EGB, the mismatch is generally minimized when $\alpha_{\mathrm{STV}}$ is approximately one order of magnitude larger than $\hat{\alpha}$, consistent with their orbital dephasing behavior. The smallest mismatch among the combinations considered occurs between Einasto and STV, both of which exhibit relatively small deviations from Kerr.

Interestingly, for the parameter values considered here, distinguishability of at least one of the two waveforms from Kerr is a sufficient but not necessary condition for distinguishing them from each other. Even when both waveforms are individually indistinguishable from Kerr, their mutual mismatch can exceed the adopted threshold; For example, the cored-NFW model with $\eta=10^{-7}$ and the STV model with $\alpha_{\mathrm{STV}}=10^{-6}$ are individually indistinguishable from Kerr, yet their mutual mismatch reaches $1.27\times10^{-3}$.

\begin{figure}[!tb]
	\centering
	\includegraphics[width=\columnwidth]{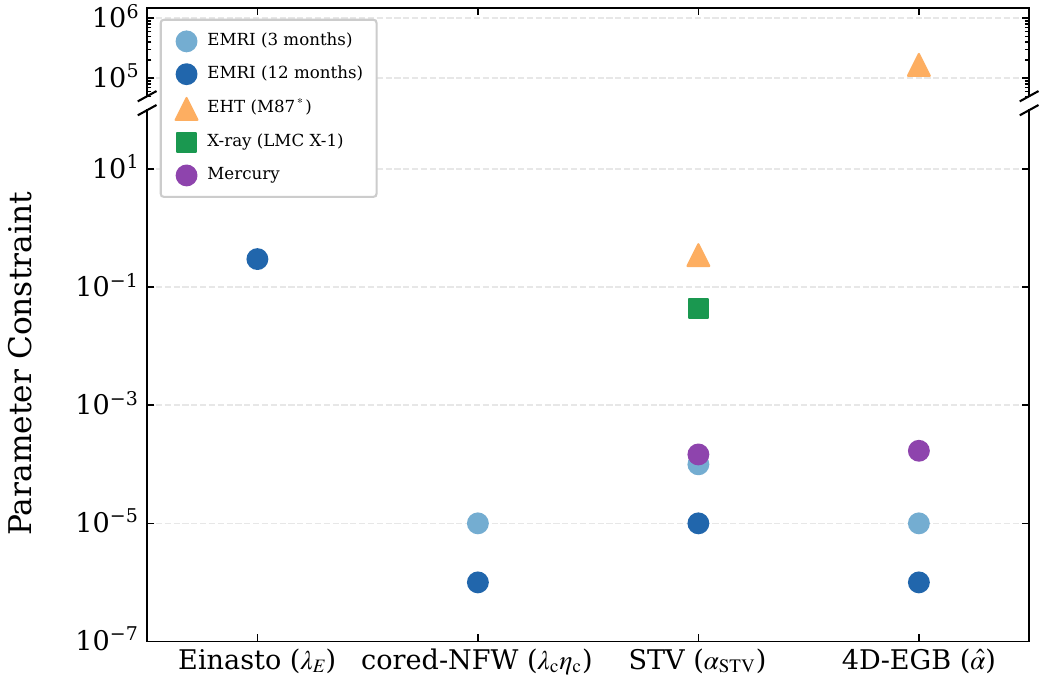}
	\caption{Sensitivity of EMRIs to the four model parameters after three and twelve months of observation. The EMRIs markers are the smallest parameters for which the mismatch relative to Kerr exceeds $10^{-3}$  For comparison, we include bounds from Mercury's perihelion precession, EHT observations of black hole shadows~\cite{kuangConstrainingModifiedGravity2022,kumarRotatingBlackHoles2020}, and X-ray fitting of LMC~X-1~\cite{liuRelativisticThermalEmission2026}.}
	\label{fig:results-constraints}
\end{figure}

Finally, based on the adopted mismatch criterion, we estimate the sensitivity of EMRIs to the model parameters. Figure~\ref{fig:results-constraints} summarizes the smallest sampled parameter values for which the waveforms are distinguishable from Kerr after three and twelve months of observation, together with constraints from other observations. After three months, deviations from Kerr can be distinguished for cored-NFW with $\eta=10^{-5}$, STV with $\alpha_{\mathrm{STV}}=10^{-4}$, and 4D-EGB with $\hat{\alpha}=10^{-5}$, whereas the Einasto model remains indistinguishable from Kerr over the parameter range considered. Extending the observation to twelve months improves the sensitivity to each of the former three parameters by one order of magnitude and allows the Einasto model with $\lambda_E=0.30$ to be distinguished from Kerr.
\section{Systematic Deviations in Waveforms Mismatch}
\label{sec:errors}
Studies of EMRIs in modified gravity and DM environments generally involve approximations to both the background spacetime and the GW fluxes. Since probing these effects requires accurate waveform calculations, it is important to assess the waveform mismatches introduced by these approximations. Geometric deviations may become more pronounced in the strong-field region, whereas even small differences in the GW fluxes may lead to substantial waveform deviations as their effects accumulate throughout the inspiral. To investigate their respective contributions, we first evolve the orbits in a fixed Kerr background using the GW fluxes of different models. For comparison, we also consider Ryan's 1.5PN fluxes~\cite{ryanEffectGravitationalRadiation1995} and the 2PN fluxes of Gair and Glampedakis~\cite{gairImprovedApproximateInspirals2006}, with the corresponding inclination conversion given in Appendix~\ref{app:reference-pn-fluxes}. We then evolve the orbits in different background spacetimes using the same Kerr third-order far-field fluxes. In addition, we consider the mismatches introduced by multipole truncation and numerical differentiation as common references.

Figure~\ref{fig:errors-comparison} compares the waveform mismatches relative to the Kerr inspiral driven by the third-order far-field fluxes. Panel (a) reproduces the results of Sec.~\ref{sec:result}, where both the background geometry and the fluxes vary among the models. Panels (b) and (c) isolate the effects of changing only the flux prescription and only the background geometry, respectively. Since the third-order far-field fluxes of 4D-EGB gravity coincide with those of Kerr at fixed orbital parameters, we consider only Einasto, cored-NFW, and STV, adopting the smallest parameter for which the twelve-month mismatch in panel (a) exceeds the threshold. In all three panels, the yellow dotted and teal dashed curves represent the mismatches introduced by multipole truncation and different finite-difference schemes, respectively, for the same Kerr inspiral. Compared with panel (a), considering either the flux differences or the geometric deviations alone generally leads to smaller mismatches and can even alter the distinguishability of the waveforms from Kerr. In particular, the twelve-month mismatches for Einasto in panel (b) and cored-NFW in panel (c) fall below the adopted threshold. For Einasto and STV, the flux differences produce smaller mismatches than the geometric deviations, whereas for cored-NFW, this ordering reverses from the seventh month onward. We attribute the generally smaller contribution from flux differences to the fact that the background metric determines both the orbital frequencies and the coefficients of the evolution equations, whereas the fluxes enter through the balance equations.

As shown in Table~\ref{tab:flux-comparison}, the relative deviations of the Einasto, cored-NFW, and STV fluxes remain below $0.003\%$ at both ends of the common evolution interval. In contrast, the energy fluxes of Ryan's 1.5PN and the 2PN prescriptions differ from the Kerr third-order far-field flux by approximately $5\%$ at the end of the interval. Both PN prescriptions produce substantially larger waveform mismatches than the three models in panel (a). As discussed above, the cumulative effects of flux differences lead to a more pronounced upward trend in panel (b) than in panel (c).  We also associate the slower accumulation of waveform differences in panel (c) with the modest variation of the metric deviations over the narrow radial interval from $r=9M$ to $r=6.5M$. The fluctuations in the mismatch may be partly attributed to the maximization of the overlap over the relative time shift. Overall, our results show that the systematic deviations introduced by flux approximations, multipole truncation, and numerical differentiation can exceed those induced by DM and modified gravity.
\begin{table}[!b]
	\centering
	\caption{Relative deviations (\%) of the GW fluxes from the Kerr third-order far-field fluxes along the respective inspirals in a fixed Kerr background. Here, $\delta F\equiv(F-F_{\mathrm{Kerr}})/F_{\mathrm{Kerr}}$, where $F$ denotes either $\langle\dot{\mathcal{E}}\rangle$ or $\langle\dot{\mathcal{L}}_z\rangle$. The parameters are $\lambda_E=0.30$, $(\lambda_c,\eta)=(1,10^{-6})$, and $\alpha_{\mathrm{STV}}=10^{-5}$.}
	\label{tab:flux-comparison}
	\footnotesize
	\setlength{\tabcolsep}{0.8pt}
	\renewcommand{\arraystretch}{1.38}
	\begin{tabular*}{\columnwidth}{@{\extracolsep{\fill}}lcccc@{}}
		\toprule
		Flux & $\delta\langle\dot{\mathcal{E}}\rangle(T_0)$ & $\delta\langle\dot{\mathcal{L}_{z}}\rangle(T_0)$ & $\delta\langle\dot{\mathcal{E}}\rangle(T_{\mathrm{com}})$ & $\delta\langle\dot{\mathcal{L}_{z}}\rangle(T_{\mathrm{com}})$\\
		\cmidrule(r){1-1}\cmidrule(lr){2-3}\cmidrule(l){4-5}
		Einasto & $-3.88{\times}10^{-7}$ & $-3.20{\times}10^{-7}$ & $-8.20{\times}10^{-4}$ & $-6.53{\times}10^{-4}$\\
		cored-NFW & $+3.09\times 10^{-4}$ & $+2.65\times 10^{-4}$ & $+1.49\times 10^{-3}$ & $+1.12\times 10^{-3}$\\
		STV & $-3.36\times 10^{-4}$ & $-2.77\times 10^{-4}$ & $-2.11\times 10^{-3}$ & $-1.58\times 10^{-3}$\\
		\midrule
		Ryan 1.5PN & $-0.598$ & $+0.0131$ & $-4.91$ & $-2.53$\\
		2PN & $-2.09\phantom{0}$ & $-1.40\phantom{00}$ & $+5.03$ & $+5.73$\\
		\bottomrule
	\end{tabular*}
\end{table}

Finally, we note an interesting feature of the orbital evolution in cases (b) and (c). In case (c), when driven by the same Kerr third-order far-field fluxes, all three models exhibit a slower inspiral than Kerr. However,  cored-NFW exhibits a positive dephasing, whereas Einasto and STV exhibit a negative dephasing. In particular, the positive dephasing of cored-NFW first increases and then decreases because its orbit-averaged azimuthal frequency is initially higher than the Kerr value but becomes lower at later times. We attribute this behavior to the deviation of the background metric. Similarly, in case (b), the 2PN flux magnitudes are initially smaller than those of the Kerr third-order far-field approximation but become substantially larger later in the inspiral; These results suggest that the interplay between geometry and GW fluxes can lead to complex, model-dependent deviations from Kerr EMRIs.
\par
\onecolumngrid
\vspace{12pt}
\noindent\begin{minipage}[b]{\textwidth}
	\centering
	\includegraphics[width=\textwidth]{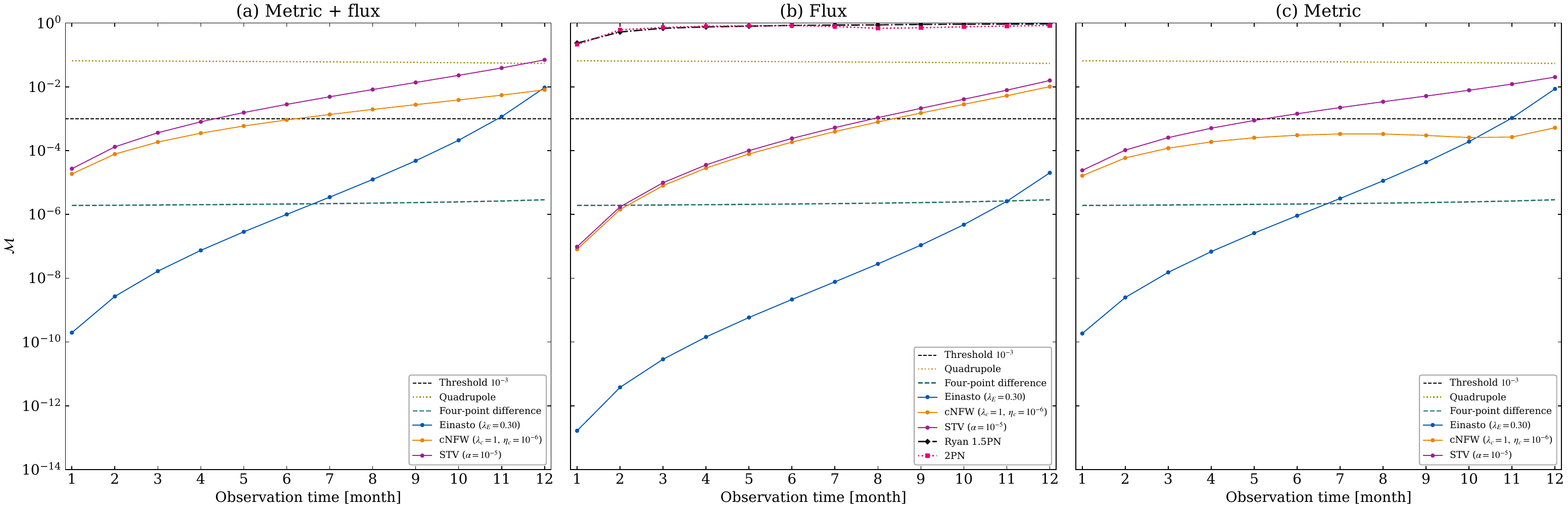}
	\captionof{figure}{Waveform mismatches relative to the Kerr inspiral driven by the third-order far-field fluxes. The three panels show the effects of varying: (a) both the background geometry and GW fluxes, (b) only the fluxes in a fixed Kerr background, and (c) only the background geometry while retaining the Kerr third-order far-field flux prescription. Panel (b) also includes Ryan's 1.5PN and the 2PN fluxes prescription. For the same Kerr inspiral, the yellow dotted curve compares the quadrupole and quadrupole--octupole waveforms computed using four-point forward differences, while the teal dashed curve compares the quadrupole--octupole waveforms computed using four- and five-point forward differences.}
	\label{fig:errors-comparison}
\end{minipage}
\par
\vspace{12pt}
\twocolumngrid

\section{CONCLUSIONS}
\label{sec:conclusions}
Both the DM environment surrounding an SMBH and deviations from GR can leave imprints on EMRIs waveforms~\cite{barausseCanEnvironmentalEffects2014,ziProbingBeyondvacuumGeneral2026}. In this work, we first investigate whether the EMRIs waveforms predicted by the DM and modified-gravity models can be distinguished from Kerr waveforms, then examine whether the effects of DM and modified gravity can be distinguished from each other.

Specifically, we provide a unified description of the cored-NFW and Einasto DM models and the STV and 4D-EGB theories of gravity within a class of axisymmetric, nonvacuum spacetimes of Petrov type D~\cite{guoTeukolskylikeEquationsNonvacuum2024}. In all four models, deviations from Kerr are entirely encoded in a single radial function $\mu_i(R)$, with $\mu_i(R)=1$ corresponding to Kerr. Tahura's et al.~\cite{tahuraProbingBeyondKerrSpacetimes2026} independently work also employed the same class of metrics to probe the signatures of modified gravity with quasicircular equatorial EMRIs. Here, we consider inclined spherical orbits and neglect dynamical friction due to DM. Within this unified framework, we derive analytical expressions for the third-order far-field quadrupole fluxes and use them to drive the adiabatic evolution. We then construct the corresponding NK waveforms in the quadrupole--octupole approximation.

Relative to Kerr, the cored-NFW model exhibits larger GW flux magnitudes at the same elapsed inspiral time, a shorter inspiral duration, and a positive orbital dephasing, whereas STV and 4D-EGB exhibit the opposite behavior. The deviations in the Einasto model have the same signs as those in the modified-gravity models, but the vast majority of its orbital dephasing accumulates during the second half of the inspiral. These differences are also reflected in the waveform mismatches. In particular, the mismatch in the Einasto model remains small during most of the inspiral but increases rapidly at late times, consistent with its orbital dephasing. For a mass ratio of $m/M=10^{-5}$, extending the observation from three to twelve months improves the sensitivity to the cored-NFW, STV, and 4D-EGB parameters by one order of magnitude and allows the Einasto model to be distinguished from Kerr. After twelve months of observation, the smallest parameters for which the mismatch relative to Kerr exceeds $10^{-3}$ are $\lambda_E=0.30$ for Einasto, $\eta=10^{-6}$ with $\lambda_c=1$ for cored-NFW, $\alpha_{\mathrm{STV}}=10^{-5}$ for STV, and $\hat{\alpha}=10^{-6}$ for 4D-EGB. The latter two values are approximately one and two orders of magnitude below the respective bounds we estimate from Mercury's perihelion precession. Direct comparisons of the twelve-month waveforms further show that, for the model pairs considered here, the two waveforms are distinguishable whenever at least one of them is distinguishable from Kerr. Interestingly, even two waveforms that are individually indistinguishable from Kerr can be distinguished from each other.

Finally, by varying the background geometry and GW fluxes separately, we find that geometric deviations generally produce larger waveform mismatches than flux differences, considering either contribution alone generally underestimates the waveform mismatch and may even alter the distinguishability of EMRIs from Kerr. For cored-NFW, the inspiral proceeds faster than Kerr with its own fluxes but more slowly with the Kerr flux prescription, while exhibiting a positive orbital dephasing in both cases. This is because differences in the orbit-averaged azimuthal frequencies lead to the accumulation of orbital dephasing. In the latter case, the initially higher azimuthal frequency leads to a phase advance that is only partially offset by the lower frequency at later times. These results illustrate how the interplay between the background geometry and GW fluxes can lead to complex, model-dependent deviations from Kerr in both the orbital evolution and gravitational waveforms. Notably, these results also show that systematic deviations in waveform modeling can exceed the waveform deviations induced by DM and modified gravity.

A natural extension of the present work would be to consider eccentric, inclined orbits and perform parameter estimation incorporating LISA noise and the TDI response. It would also be interesting to include dynamical friction due to DM and scalar radiation from a scalar-charged secondary in appropriate modified theories of gravity. Furthermore, calculating the GW fluxes within the Teukolsky formalism would allow us to further investigate the effects of DM and modified gravity on EMRIs dynamics and waveforms more accurately.

\begin{acknowledgments}
Y.L.~Huang thanks Professor Shaoqi Hou for helpful discussions. This work is supported by the National Natural
Science Foundation of China (No.11922303) and Natural Science Foundation of Shandong Province Nos. ZR2023MA014.
\end{acknowledgments}
\appendix
\section{Constants of motion for spherical orbits}
\label{app:spherical-orbit-coefficients}
The coefficients in Eqs.~\eqref{eq:oe-spherical-energy} and \eqref{eq:oe-spherical-angular-momentum} are given by
\begin{align}
	\rho &\equiv \begin{vmatrix} f_0 & h_0 \\ f_0' & h_0' \end{vmatrix},\quad
	\sigma \equiv \begin{vmatrix} g_0 & h_0 \\ g_0' & h_0' \end{vmatrix},\quad
	\eta \equiv \begin{vmatrix} f_0 & g_0 \\ f_0' & g_0' \end{vmatrix} \\[6pt]
	\kappa &\equiv \begin{vmatrix} d_0 & h_0 \\ d_0' & h_0' \end{vmatrix},\quad
	\epsilon \equiv \begin{vmatrix} d_0 & g_0 \\ d_0' & g_0' \end{vmatrix}
\end{align}
where
\begin{align}
	f(R) &\equiv R^{4} + \chi^{2}(R^{2}+2R\mu_i + \Delta_i z_{m}^{2}) \\[4pt]
	g(R) &\equiv 2\chi R\mu_i \\[4pt]
	h(R) &\equiv \frac{\Delta_i}{1-z_{m}^{2}} - \chi^{2} \\[4pt]
	d(R) &\equiv \Delta_i\,(R^{2}+\chi^{2}z_{m}^{2})
\end{align}
Here, the subscript $0$ denotes evaluation at $R_0=p$, and primes denote derivatives with respect to $R$ at fixed $z_{\mathrm{m}}$ and model parameters.

\section{GW fluxes and adiabatic evolution}
\label{app:flux-evolution-coefficients}
\subsection{Far-field expansion coefficients}
\label{app:far-field-coefficients}
The model-dependent coefficients $w_0,\ldots,w_3$ in Eqs.~\eqref{eq:oe-far-field-polar-rate} and \eqref{eq:oe-far-field-azimuthal-rate} are given below.

For the cored-NFW model, we introduce $\ell=\ln(p/\lambda_c)$ and define
\begin{align}
	A&=2+\eta\lambda_c(2\ell-3),\notag\\
	B&=\eta\lambda_c^2\bigl[-6+\eta(4\ell^2-8\ell+3)\bigr],\notag\\
	F&=6+\eta\lambda_c(6\ell-5).
	\label{eq:app-cnfw-auxiliary}
\end{align}
Expanding the orbital equations for $\lambda_c/p\ll1$, we obtain
\begin{align}
	w_0&=\sqrt{\frac{A}{2}},\qquad w_1=-\frac{B}{2\sqrt{2A}},\notag\\[4pt]
	w_2&=-\frac{\chi F}{2}x,\qquad
	w_3=\chi\bigl[2+\eta\lambda_c(2\ell-1)\bigr].
	\label{eq:app-cnfw-rates}
\end{align}
For the Einasto model, we retain the full exponential dependence of $\mu_{\mathrm E}(p)$. Defining $U=\mu_{\mathrm E}(p)$ and $V=p\mu_{\mathrm E}'(p)$, we obtain
\begin{align}
	w_0&=\sqrt{U-V},\qquad w_1=0,\notag\\
	w_2&=-\chi (3U-V)x,\qquad w_3=2\chi U.
	\label{eq:app-einasto-rates}
\end{align}
For STV gravity, we obtain
\begin{align}
	w_0&=1,\qquad w_1=-\frac{\alpha_{\mathrm{STV}}}{2(1+\alpha_{\mathrm{STV}})},\notag\\
	w_2&=-3\chi x,\qquad w_3=2\chi.
	\label{eq:app-stv-rates}
\end{align}
At the order retained here, Kerr and 4D-EGB gravity have the same expansion coefficients,
\begin{align}
	w_0=1,\quad w_1=0,\quad w_2=-3\chi x,\quad w_3=2\chi.
	\label{eq:app-kerr-egb-rates}
\end{align}
Note that $x=\cos\iota$ is the inclination parameter.
\subsection{Adiabatic-evolution coefficients}
\label{app:adiabatic-coefficients}

The explicit expressions for the coefficients in Eq.~\eqref{eq:oe-adiabatic-evolution} are given by
\begin{widetext}
	\begin{align}
		C_{11}={}&
		\Bigl\{4R_0\bigl[2\mathcal E(R_0^2+\chi^2)-\chi\mathcal L_z\bigr]
		+2\chi(\mathcal L_z-\chi\mathcal E)\Delta'\Bigr\}
		\notag\\
		&\times\Bigl\{4\mathcal E R_0
		\bigl[\mathcal E(R_0^2+\chi^2)-\chi\mathcal L_z\bigr]
		-2R_0\Delta
		-\bigl[(\mathcal L_z-\chi\mathcal E)^2+Q+R_0^2\bigr]\Delta'\Bigr\}
		\notag\\
		&-2\Bigl\{(R_0^2+\chi^2)
		\bigl[\mathcal E(R_0^2+\chi^2)-\chi\mathcal L_z\bigr]
		+\chi(\mathcal L_z-\chi\mathcal E)\Delta\Bigr\}
		\notag\\
		&\times\Bigl\{8\mathcal E^2R_0^2
		+4\mathcal E\bigl[\mathcal E(R_0^2+\chi^2)-\chi\mathcal L_z\bigr]
		-2\Delta-4R_0\Delta'
		-\bigl[(\mathcal L_z-\chi\mathcal E)^2+Q+R_0^2\bigr]\Delta''\Bigr\},
		\label{eq:app-c11}\\[6pt]
		C_{12}={}&
		-2\bigl[2\chi\mathcal E R_0
		+(\mathcal L_z-\chi\mathcal E)\Delta'\bigr]
		\notag\\
		&\times\Bigl\{4\mathcal E R_0
		\bigl[\mathcal E(R_0^2+\chi^2)-\chi\mathcal L_z\bigr]
		-2R_0\Delta
		-\bigl[(\mathcal L_z-\chi\mathcal E)^2+Q+R_0^2\bigr]\Delta'\Bigr\}
		\notag\\
		&+2\Bigl\{\chi\bigl[\mathcal E(R_0^2+\chi^2)-\chi\mathcal L_z\bigr]
		+(\mathcal L_z-\chi\mathcal E)\Delta\Bigr\}
		\notag\\
		&\times\Bigl\{8\mathcal E^2R_0^2
		+4\mathcal E\bigl[\mathcal E(R_0^2+\chi^2)-\chi\mathcal L_z\bigr]
		-2\Delta-4R_0\Delta'
		-\bigl[(\mathcal L_z-\chi\mathcal E)^2+Q+R_0^2\bigr]\Delta''\Bigr\},
		\label{eq:app-c12}\\[6pt]
		C_{21}={}&
		4R_0\Delta\bigl[2\mathcal E(R_0^2+\chi^2)-\chi\mathcal L_z\bigr]
		\notag\\
		&-2(R_0^2+\chi^2)
		\bigl[\mathcal E(R_0^2+\chi^2)-\chi\mathcal L_z\bigr]\Delta',
		\label{eq:app-c21}\\[6pt]
		C_{22}={}&
		-4\chi\mathcal E R_0\Delta
		+2\chi\bigl[\mathcal E(R_0^2+\chi^2)-\chi\mathcal L_z\bigr]\Delta',
		\label{eq:app-c22}\\[6pt]
		d={}&
		8\mathcal E^2R_0^2\Delta
		+4\mathcal E\bigl[\mathcal E(R_0^2+\chi^2)-\chi\mathcal L_z\bigr]\Delta
		-2\Delta^2
		\notag\\
		&-4\mathcal E R_0
		\bigl[\mathcal E(R_0^2+\chi^2)-\chi\mathcal L_z\bigr]\Delta'
		-2R_0\Delta\Delta'
		\notag\\
		&+\bigl[(\mathcal L_z-\chi\mathcal E)^2+Q+R_0^2\bigr]
		\bigl[(\Delta')^2-\Delta\Delta''\bigr].
		\label{eq:app-evolution-denominator}
	\end{align}
\end{widetext}
Here, all orbital quantities are evaluated at the same BL coordinate time $T$, and $\Delta=\Delta_i(R_0)$, with primes denoting derivatives with respect to $R$ evaluated at $R=R_0$.

\subsection{Inclination conversion for the 1.5PN and 2PN fluxes}
\label{app:reference-pn-fluxes}
In typically NK method, their incline angular define as
\begin{align}
	Q=\mathcal L_z^2\tan^2\iota_{\mathrm{GG}}
\end{align}
The orbital inclination used in Ryan's 1.5PN fluxes~\cite{ryanEffectGravitationalRadiation1995} and the 2PN fluxes of Gair and Glampedakis~\cite{gairImprovedApproximateInspirals2006} is defined through the Carter constant as
\begin{align}
	x_{\mathrm{GG}}(p,x,\chi)
	&\equiv\cos\iota_{\mathrm{GG}}
	=\frac{\mathcal L_z(p,x,\chi)}
	{\sqrt{\mathcal L_z^2(p,x,\chi)+Q(p,x,\chi)}}\notag\\[0.5em]
	&=\frac{x}{
		\sqrt{1+\dfrac{\chi^2(1-\mathcal E^2)x^2(1-x^2)}{\mathcal L_z^2}}
	}.
\end{align}
For the inspiral calculations in Sec.~\ref{sec:errors}, including the flux comparison in Table~\ref{tab:flux-comparison}, we apply the above conversion throughout the evolution.

\bibliography{references}

\end{document}